\documentclass[aps,prd,onecolumn,superscriptaddress,nofootinbib]{revtex4-2}

\usepackage{amsmath,amssymb,bm,graphicx,xcolor}
\usepackage{mathtools,empheq}
\usepackage[colorlinks=true,citecolor=blue,linkcolor=blue]{hyperref}

\newcommand{\rA}{\langle r^2\rangle_A^{\phi}}
\newcommand{\rD}{\langle r^2\rangle_D^{\phi}}
\newcommand{\rS}{\langle r^2\rangle_S^{\phi}}
\newcommand{\sigs}{\sigma_{s\phi}}
\newcommand{\Veff}{V_{\rm eff}}
\newcommand{\Vgrav}{V_{\rm grav}}
\newcommand{\Vsig}{V_{\sigma}}
\newcommand{\GeVm}{\,{\rm GeV}^{-3}}
\newcommand{\rAo}{\langle r^2\rangle_A^{\omega}}
\newcommand{\rDo}{\langle r^2\rangle_D^{\omega}}
\newcommand{\rSo}{\langle r^2\rangle_S^{\omega}}
\newcommand{\sigo}{\sigma_{\omega}}
\newcommand{\aY}{\alpha_{\Upsilon}(2S)}
\newcommand{\Dphi}{\mathcal{D}_\phi(0)}
\newcommand{\Do}{\mathcal{D}_\omega(0)}

\begin{document}
\title{Hadroquarkonium recalibrated: data-driven polarizabilities and the $\psi(2S)$ pentaquark and tetraquark states}

\author{H.~Alharazin}
\affiliation{Institut f\"ur Theoretische Physik II, Ruhr-Universit\"at Bochum, D-44780 Bochum, Germany}
\author{J.~Yu.~Panteleeva}
\affiliation{Institut f\"ur Theoretische Physik II, Ruhr-Universit\"at Bochum, D-44780 Bochum, Germany}
\author{I.~A.~Perevalova}
\affiliation{Irkutsk University, Russia}

\date{\today}

\begin{abstract}
Hadroquarkonium binds a compact quarkonium to a light hadron through the chromoelectric dipole interaction, whose strength is the product of the quarkonium chromoelectric polarizability $\alpha$ and the energy--momentum-tensor densities of the hadron. We recalibrate this picture on the dispersive nucleon gravitational form factors, propagating their uncertainties, and restore the quark-mass term of the QCD trace anomaly. Read as the $\psi(2S)N$ pentaquark, the $P_c(4440)/P_c(4457)$ doublet fixes the two quarkonium parameters of the framework: $\alpha(2S)=10.9\,^{+5.9}_{-4.1}\GeVm$ from its mass, and the transition ratio $\alpha_{\rm tr}/\alpha$ from its two widths;  everything that follows uses no further quarkonium input. Confronted with the lattice $J/\psi$--$N$ scattering length, the same potential returns $\alpha(1S)=2.3\pm0.7\GeVm$. Carried unchanged to the hidden-charm tetraquarks, the calibration singles out $\chi_{c1}(4274)$ among the seven $J/\psi\,\phi$ structures and predicts a $\psi(2S)\omega$ triplet near $4.4$~GeV. By heavy-quark spin symmetry every $\psi(2S)$ state has an $\eta_c(2S)$ partner about $47$~MeV below it. For the $\Upsilon(2S)N$ pentaquark the same nucleon yields the existence condition $\aY>0.58\,\alpha(2S)$, which the leading-order estimate does not reach.
\end{abstract}

\maketitle

\section{Introduction}

Hadroquarkonium~\cite{Voloshin:1979uv,Peskin:1979va,Bhanot:1979vb,Voloshin:2007dx,Dubynskiy:2008mq} provides a QCD-inspired dynamical picture of exotic hadrons with hidden heavy flavour: the colour field of a light hadron polarizes a small colour-singlet $\bar QQ$ pair, which binds to it. In the heavy-quark limit the interaction is governed by the QCD multipole expansion, the leading term being the chromoelectric dipole coupling, and the resulting potential is the product of a single quarkonium property, the chromoelectric polarizability $\alpha$,  and the EMT densities of the light hadron~\cite{Eides:2015dtr,Perevalova:2016dln}. The approach describes the LHCb pentaquark $P_c(4450)$ as a $\psi(2S)$--$N$ bound state~\cite{Eides:2015dtr,Perevalova:2016dln}, an alternative to the $\Sigma_c\bar D^{(*)}$ molecular interpretation~\cite{Liu:2019tjn,Du:2019pij}, predicted its splitting into the nearly degenerate $P_c(4440)$ and $P_c(4457)$~\cite{Eides:2017xnt,Eides:2019tgv}, and is supported by lattice studies of the $J/\psi$--$N$ potential~\cite{Sugiura:2017vks,Polyakov:2018aey}. In those works the polarizability was fitted
to the pentaquark mass through nucleon densities in the Skyrme model and the chiral quark--soliton model.

In Ref.~\cite{Panteleeva:2018ijz} the same formalism was applied to the hidden-charm, hidden-strangeness structures seen by LHCb in the $J/\psi\,\phi$ spectrum~\cite{LHCb:2016nsl}, treated as $\psi(2S)$--$\phi$ bound states. Since nothing was known about the EMT densities of the $\phi$, the paper scanned an agnostic three-parameter box  and could only establish that the resulting $(\Gamma,M)$ pairs collapse onto a narrow band --- an ``approximate universality'' -- with $X(4274)$ lying on it. No prediction of $M$ was possible.

Four things have changed since.

\emph{(i) The nucleon EMT is now constrained by data.} The polarizability is the most consequential input of the framework, and it was fitted through model densities. The dispersive analysis of Refs.~\cite{Cao:2024zlf,Cao:2025dkv} provides nucleon gravitational form factors (GFFs) with published uncertainties over a finite $t$ range, and the definition of the corresponding spatial densities is now understood much better (see e.g.,~\cite{Panteleeva:2022uii,Panteleeva:2023evj}). This makes a data-driven recalibration possible.

\emph{(ii) The spin-one EMT is under control.} The complete set of GFFs of a spin-one particle and the multipole decomposition of its static densities were constructed in Ref.~\cite{Polyakov:2019lbq}; the gluon GFFs of the $\rho$ have been computed on the lattice~\cite{Pefkou:2021fni}, and model calculations of its full GFFs exist~\cite{Sun:2020wfo,Freese:2019bhb}; see also Ref.~\cite{Kim:2022wkc}. This is a qualitative change in what is computable, though not yet a source of numbers for the $\phi$.

\emph{(iii) The strange scalar force cannot be dropped.} In every previous hadrocharmonium paper the light-quark mass term in the trace of the EMT was ``temporarily omitted''~\cite{Eides:2017xnt} and never restored. For the nucleon this is defensible: the $u,d$ sigma term is a few percent of $m_N$. For the $\phi$, to a good approximation a pure $\bar ss$ state, the strange sigma term $\sigs\simeq m_s\langle\phi|\bar ss|\phi\rangle$ is a quarter of $m_\phi$. Restoring it produces an additional \emph{repulsive} potential proportional to the $\phi$ scalar density, which we show shifts the $\psi(2S)$--$\phi$ mass by more than 100 MeV.

\emph{(iv) The measurement moved.} The LHCb amplitude analysis of $9\,{\rm fb}^{-1}$~\cite{LHCb:2021uow} supersedes Ref.~\cite{LHCb:2016nsl}: the state still named $\chi_{c1}(4274)$ now has $M=4294\pm4\,^{+3}_{-6}$~MeV and $\Gamma=53\pm5\pm5$~MeV, and the $J/\psi\,\phi$ spectrum contains seven structures rather than four.

Section~\ref{sec:pot} assembles the framework once; Secs.~\ref{sec:pentaquark}, \ref{sec:input} and~\ref{sec:bottom} apply it to the nucleon, which fixes $\alpha$ and $\alpha_{\rm tr}/\alpha$, to the $\phi$ and the $\omega$, and to the bottom sector, and Sec.~\ref{sec:summary} summarizes.

\section{The framework: potential, densities and a degeneracy theorem}
\label{sec:pot}

\subsection{From the dipole Hamiltonian to the trace anomaly}
The potential is derived once, for a generic light hadron $h$ of mass $m_h$, which enters only through its EMT and scalar densities. In the leading order of the QCD multipole expansion the interaction of a small colour-singlet $\bar{c}c$ pair in an $S$-wave state with an external gluon field is
\begin{equation}
  H_{\rm eff}(\bm{x}) = -\tfrac12\,\alpha\,
  \bm{E}^a(\bm{x})\!\cdot\!\bm{E}^a(\bm{x}),
  \label{eq:Heff}
\end{equation}
where $\alpha$ is the chromoelectric polarizability of the quarkonium state and $\bm{E}^a$ contains the strong coupling $g_c$, renormalized at the scale of the quarkonium radius~\cite{Perevalova:2016dln,Eides:2017xnt}.

Separating $\bm{E}^2$ into a scalar and a $00$ piece,
\begin{equation}
  \bm{E}^2=\frac{\bm{E}^2-\bm{B}^2}{2}+\frac{\bm{E}^2+\bm{B}^2}{2}
  =g_c^2\left[-\frac{G^2}{4}+T^{g}_{00}\right],
  \label{eq:E2}
\end{equation}
where on the right-hand side the coupling has been taken out of the field.
The first term is fixed by the QCD scale anomaly
\begin{equation}
  \theta^\mu_{\ \mu}
  = \frac{\beta(g_s)}{2g_s}\,G^2
  + \sum_q m_q\,(1+\gamma_m)\,\bar{q}q ,
  \label{eq:anomaly}
\end{equation}
with $g_s$ the running coupling at the scale of the light hadron, $\beta(g_s)=-b\,g_s^3/(16\pi^2)$ and $b=\tfrac{11}{3}N_c-\tfrac23 N_f$, so $b=9$ for the $N_f=3$ flavours we use. The product $m_q\bar qq$ is renormalization-group invariant. Relative to it, the $\gamma_m$ term is an $\mathcal{O}(\alpha_s)$ correction, of the same order as the two-loop term of $\beta(g_s)$. Working throughout with the one-loop $\beta$-function, we consistently drop the $\gamma_m$ term as well. Inverting Eq.~(\ref{eq:anomaly}) then gives 
\begin{equation}
  -\frac{G^2}{4}
  =\frac{8\pi^2}{b\,g_s^2}\Big[\theta^\mu_{\ \mu}-\sum_q m_q\bar{q}q\Big] .
  \label{eq:G2}
\end{equation}

This is the step at which the quark-mass term was dropped in Refs.~\cite{Eides:2015dtr,Eides:2017xnt,Perevalova:2016dln,Panteleeva:2018ijz,Eides:2019tgv}. Keeping it, inserting Eqs.~(\ref{eq:E2}) and (\ref{eq:G2}) into (\ref{eq:Heff}), taking the expectation value in the light-hadron state $|h\rangle$ and using for the gluon energy density $T^{g}_{00}(\bm{r})=\xi_s\,T_{00}(\bm{r})$~\cite{Novikov:1980fa}, we obtain
\begin{empheq}[box=\fbox]{align}
  \Veff(\bm{r}) &= \Vgrav(\bm{r}) + \Vsig(\bm{r}),
  \label{eq:Vtot}\\[2pt]
  \Vgrav(\bm{r}) &= -\alpha\,\frac{4\pi^2}{b}\,\frac{g_c^2}{g_s^2}
     \Big[\nu\,T_{00}(\bm{r}) - 3\,p(\bm{r})\Big],
  \label{eq:Vgrav}\\[2pt]
  \Vsig(\bm{r}) &= \alpha\,\frac{4\pi^2}{b}\,\frac{g_c^2}{g_s^2}\;
     \sigma_h(\bm{r}),
  \label{eq:Vsig}
\end{empheq}
with $\nu=1+\xi_s\,b\,g_s^2/(8\pi^2)$, $\theta^\mu_{\ \mu}=T_{00}-3p$, where $p\equiv\tfrac13T^{ii}$ so that the traceless (shear) part of $T^{ij}$ drops out identically, and
\begin{equation}
  \sigma_h(\bm{r})\equiv\sum_{q=u,d,s} m_q\,
  \langle h|\,\bar{q}q(\bm{r})\,|h\rangle ,
  \qquad
  \int\! d^3r\,\sigma_h(\bm{r})=\sigma_h ,
  \label{eq:sigdens}
\end{equation}
with $\sigma_h$ the sigma term of $h$. Since $\sigma_h(\bm r)\ge0$, $\Vsig$ is repulsive. For a light hadron with spin, the densities, and with them $\Veff$, decompose into a monopole part and higher multipoles of the hadron's spin operator (Sec.~\ref{sec:densities}, Appendix~\ref{app:multipole}). Equations~(\ref{eq:Vtot})--(\ref{eq:sigdens}) are written for the monopole part, which is the only one that acts in an $S$ wave at first order (Sec.~\ref{sec:theorem}).

Using $\int d^3r\,T_{00}(\bm{r})=m_h$ and the von Laue condition $\int d^3r\,p(\bm{r})=0$~\cite{Polyakov:2002yz,Polyakov:2018zvc}, the volume integral of the potential is model independent:
\begin{equation}
  \int d^3r\,\Veff(\bm{r})
  = -\alpha\,\frac{4\pi^2}{b}\,\frac{g_c^2}{g_s^2}\,
    \big[\,\nu\, m_h-\sigma_h\,\big].
  \label{eq:sumrule}
\end{equation}
For the $\phi$, with $\sigs\simeq260$~MeV (Sec.~\ref{sec:input_num}) and $\nu=1.35$, the scalar term removes $\sigs/(\nu m_\phi)\simeq19\%$ of the integrated attraction.

The sum rule fixes the integral of $\Veff$, not its sign. Where $3p+\sigma_h$ exceeds $\nu T_{00}$ the potential is repulsive: a repulsive core. Nothing forbids one --- these densities are defined relative to the vacuum, so each is a difference of two positive quantities and may have either sign. In our input a core appears only at small $r$, and only once the form factors are continued beyond the last measured point; inside the measured range they are well behaved (App.~\ref{app:inputs}). Small $r$ is where the $\psi(2S)$ sits, so rather than let that continuation set the calibration we call densities admissible if
\begin{equation}
  \nu\,T_{00}(r)-3p(r)-\sigma_h(r)\ge0
  \qquad\text{for}\qquad r\ge r_{\min}\simeq0.14~{\rm fm};
  \label{eq:admissible}
\end{equation}
below $r_{\min}$ the static densities lose their meaning and the data no longer resolve them. The nucleon densities at the central input values satisfy Eq.~(\ref{eq:admissible}) at all $r$, and we use the same $r_{\min}$ in every sector.

\subsection{The Schr\"odinger equation and the decay width}
\label{sec:rigid}

As in Refs.~\cite{Eides:2015dtr,Perevalova:2016dln,Panteleeva:2018ijz}, the quarkonium--hadron system is treated as a non-relativistic two-body problem: an $S$-wave bound state obeys the radial Schr\"odinger equation
\begin{equation}
  \Big[-\frac{1}{2\mu_2}\,\frac{d^2}{dr^2}+\Veff(r)\Big]\,u(r)
  = E_{\rm bind}\,u(r),
  \qquad u(r)=\sqrt{4\pi}\,r\,\Psi(r),
  \label{eq:schrod}
\end{equation}
with $\mu_2$ the reduced mass of the $\psi(2S)$--$h$ system and $\Veff$ the monopole potential of Eq.~(\ref{eq:Vtot}); the bound-state mass is $M=m_{\psi(2S)}+m_h+E_{\rm bind}$ with $E_{\rm bind}<0$. 
The state decays to $J/\psi\,h$ through the transition potential obtained from $\Veff$ by the single replacement $\alpha\to\alpha_{\rm tr}\equiv|\alpha(2S\!\to\!1S)|$. To first order in this potential, with a plane wave for the $J/\psi\,h$ final state, the width is~\cite{Eides:2015dtr,Eides:2017xnt,Panteleeva:2018ijz}
\begin{equation}
  \Gamma=\frac{\mu_1|\bm q|}{\pi}\Big(\frac{\alpha_{\rm tr}}{\alpha}\Big)^{\!2}
  \Big|\int\! d^3r\,e^{-i\bm q\cdot\bm r}\,\Veff(r)\,\Psi(r)\Big|^2 ,
  \label{eq:Gborn}
\end{equation}
where $\mu_1$ is the reduced mass of the $J/\psi\,h$ system, $|\bm q|=\sqrt{2\mu_1(M-m_{J/\psi}-m_h)}$ is the decay momentum, and the wave function is normalized as $\int_0^\infty dr\,u^2(r)=\int d^3r\,|\Psi(r)|^2=1$.

The same $\Veff$ appears in the Schr\"odinger equation and in Eq.~(\ref{eq:Gborn}), so it may be eliminated. Using $\Veff\Psi=E_{\rm bind}\Psi+\nabla^2\Psi/(2\mu_2)$ and integrating by parts twice gives the relation of Ref.~\cite{Panteleeva:2018ijz}
\begin{empheq}[box=\fbox]{equation}
  \Gamma=\frac{\mu_1|\bm q|}{\pi}
  \Big(\frac{\alpha_{\rm tr}}{\alpha}\Big)^{\!2}
  \Big(|E_{\rm bind}|+\frac{\bm q^2}{2\mu_2}\Big)^{\!2}
  \big|\widetilde\Psi(\bm q)\big|^2 ,
  \label{eq:Gexact}
\end{empheq}
with $\widetilde\Psi(\bm q)=\int d^3r\,e^{-i\bm q\cdot\bm r}\,\Psi(r)$. The transition strength $\alpha_{\rm tr}$ does not enter the bound-state problem, so at fixed $\alpha$ and fixed densities of $h$ the mass and the wave function are fixed, and $\Gamma\;\propto\;\alpha_{\rm tr}^2$ holds exactly, a fact used repeatedly below. At fixed $M$, $E_{\rm bind}$ and $|\bm q|$ are fixed as well, and Eq.~(\ref{eq:Gexact}) reads 
\begin{equation}
  \Gamma=C\,x,\qquad x\equiv\Big(\frac{\alpha_{\rm tr}}{\alpha}\Big)^{\!2},\qquad
  C\equiv\frac{\mu_1|\bm q|}{\pi}\Big(|E_{\rm bind}|+\frac{\bm q^2}{2\mu_2}\Big)^{\!2}\big|\widetilde\Psi(\bm q)\big|^2,
  \label{eq:Cdef}
\end{equation}
in which only $|\widetilde\Psi(\bm q)|^2$ can vary.
Secs.~\ref{sec:alphatrN} and~\ref{sec:locus} find that it varies little: at fixed $M$, $C$ changes by about $15\%$ over the full range of $\alpha$ and by about $10\%$ with the structure of $h$. The $J/\psi\,h$ partial width of a state of given mass therefore measures the ratio $\alpha_{\rm tr}/\alpha$.

\subsection{Multipole structure and the monopole densities}
\label{sec:densities}
\label{sec:spinhalf}

For a hadron of spin $S_h\ge1$ the static EMT contains, besides the monopole, the higher multipole densities~\cite{Polyakov:2019lbq,Panteleeva:2023evj}. Appendix~\ref{app:multipole} sets the decomposition up for a light hadron $h$ of arbitrary spin $S_h$: energy density and stress tensor expand in even-rank multipoles $\ell\le2S_h$, and the potential inherits the structure
\begin{equation}
  \Veff(\bm r)=\sum_{\ell=0,2,\ldots}^{2S_h}V_\ell(r)\,\hat T_\ell,
  \qquad
  \hat T_\ell\equiv\hat{\mathcal{Q}}^{(\ell)}\!\cdot\!Y_\ell(\bm n),
  \label{eq:Vgeneral}
\end{equation}
with $\hat{\mathcal{Q}}^{(\ell)}$ the rank-$\ell$ symmetric traceless multipole operator built from the spin matrices $\hat{\bm S}_h$, $Y_\ell(\bm n)$ the traceless coordinate tensor of the same rank~\cite{Polyakov:2018rew}, $\bm n=\bm r/r$, and $\hat T_0=1$. We first fix the monopole densities and then give the potential for the nucleon and for the light vector mesons.

The monopole densities are determined by two functions, $A_h(t)$ and
$\mathcal{D}_h(t)$ with $A_h(0)=1$, and by the scalar form factor $G_S(t)$
with $G_S(0)=\sigma_h$ fixed by the Feynman--Hellmann theorem. The
hadroquarkonium framework is non-relativistic, and we therefore use the
static definition of the
densities~\cite{Jaffe:2020ebz,Panteleeva:2022uii,Panteleeva:2023evj},
\begin{align}
  \varepsilon_0(r)&=m_h\!\int\!\frac{d^3p}{(2\pi)^3}e^{i\bm{p}{\cdot}\bm{r}}A_h(-\bm{p}^2),
  \nonumber\\
  p_0(r)&=\frac{1}{6m_h}\,\frac{1}{r^2}\frac{d}{dr}r^2\frac{d}{dr}
  \!\int\!\frac{d^3p}{(2\pi)^3}e^{i\bm{p}{\cdot}\bm{r}}\mathcal{D}_h(-\bm{p}^2),
  \qquad
  \sigma_h^{(0)}(r)=\int\!\frac{d^3p}{(2\pi)^3}\,
  e^{i\bm{p}{\cdot}\bm{r}}\,G_S(-\bm{p}^2),
  \label{eq:dens}
\end{align}
the leading order in $1/m_h$ of the non-relativistic densities. Three sum
rules follow and serve as numerical checks: $\int d^3r\,\varepsilon_0=m_h$;
$\int d^3r\,p_0=0$, the von Laue
condition~\cite{Polyakov:2002yz,Polyakov:2018zvc}; and
$\int d^3r\,\sigma_h^{(0)}=\sigma_h$.

The identification of $A_h$ and $\mathcal{D}_h$ depends on the spin of $h$. For the nucleon they are the gravitational form factors $A_N$ and $\mathcal{D}_N$ in Eq.~(15) of Ref.~\cite{Panteleeva:2022uii}. For a spin-one hadron they are the combinations $A_h=\mathcal{E}_0^{\rm BF}$ and $\mathcal{D}_h=-4\,\mathcal{D}_0^{\rm BF}$ of the gravitational form factors given in Eq.~(C2) of Ref.~\cite{Panteleeva:2023evj}. None of these form factors is known for the $\phi$ or the $\omega$, and we parametrize the combinations $A_h$ and $\mathcal{D}_h$ as wholes, rather
than the individual form factors entering them (Sec.~\ref{sec:input_num}). \footnote{The Breit-frame densities~\cite{Polyakov:2002yz,Polyakov:2018zvc,Polyakov:2019lbq} differ from the static densities by recoil terms of the same order as the relativistic corrections neglected in the Schr\"odinger equation; we use them as a scheme check for the nucleon (Sec.~\ref{sec:alphacalc}).}

For $S_h=\tfrac12$ the sum in Eq.~(\ref{eq:Vgeneral}) terminates at $\ell=0$, and the potential is
\begin{equation}
  \Veff(\bm r)=V_0(r)
  =-\alpha\frac{4\pi^2}{b}\frac{g_c^2}{g_s^2}
   \Big[\nu\,\varepsilon_N(r)-3p_N(r)-\sigma_N(r)\Big],
  \label{eq:Vhalf}
\end{equation}
with $\varepsilon_N$ and $p_N$ the monopole densities of Eq.~(\ref{eq:dens}) for the nucleon and $\sigma_N$ its scalar density, which is normalized to $\sigma_{\pi N}$ (the strange contribution is neglected). It carries no tensor operator, so it is complete and the pentaquark sector needs no analogue of the approximation made below for the mesons. For $S_h=1$ the sum adds a quadrupole,
\begin{equation}
  \Veff(\bm{r}) = V_0(r) + V_2(r)\Big[(\bm{S}_h\!\cdot\!\bm{n})^2-\tfrac23\Big],
  \label{eq:Vmultipole}
\end{equation}
where $V_0$ is Eq.~(\ref{eq:Vhalf}) with the monopole densities of $h$, and $V_2$, Eq.~(\ref{eq:V2}), collects the quadrupole structures. These are unknown for the $\phi$ and the $\omega$; for the $\rho$ only the gluon form factors have been computed on the lattice, at an unphysical pion mass~\cite{Pefkou:2021fni}. We set $V_2=0$ and $\sigma_h^{(2)}=0$ throughout, so the monopole densities carry every number in this paper; the full quadrupole potential is given in Appendix~\ref{app:multipole} for use once the spin-one densities become available.

\subsection{A degeneracy theorem}
\label{sec:theorem}

An $S$-wave $\psi(2S)\otimes h$ system carries $J$ from $|S_h-1|$ to $S_h+1$, with $P=-P_h$, and $C=-C_h$ for a self-conjugate $h$: for the nucleon the doublet $J^P=\tfrac12^-,\tfrac32^-$, identified with $P_c(4440)$ and $P_c(4457)$, and for the $\phi$ and the $\omega$ the multiplet $J^{PC}=0^{++},1^{++},2^{++}$. At leading order in $1/m_Q$ the chromoelectric dipole interaction does not involve the heavy-quark spin~\cite{Voloshin:2007dx}, so the potential Eq.~(\ref{eq:Vgeneral}) contains no reference to the quarkonium spin $\bm S_\psi$. Two elementary properties of the operators $\hat T_\ell$ then determine how the higher multipoles act.

\emph{(a) $\hat T_\ell$ is a scalar under $\bm j\equiv\bm L+\bm S_h$.} Rotations of the relative coordinate are generated by $\bm L$ and those of the light-hadron spin by $\bm S_h$, so $\bm n$ and $\hat{\bm S}_h$ rotate together under $\bm j$, and a full contraction of tensors built from them
is invariant: $[\hat T_\ell,\bm j]=0$ for every $\ell$.

\emph{(b) Its diagonal $S$-wave matrix element vanishes for $\ell>0$}, since $\langle L{=}0|Y_\ell(\bm n)|L{=}0\rangle\propto \int\! d\Omega\;Y_\ell(\bm n)=0$.

By (a), and since $\bm S_\psi$ appears nowhere in the potential, the Hamiltonian commutes with $\bm j$ and with $\bm S_\psi$ separately: its eigenvalues $E_{nj}$ carry the radial quantum number and $j$, and every member of the multiplet, $J=|S_h-1|,\dots,S_h+1$, is a recoupling of the same degenerate eigenstates. Hence, to all orders in the $V_\ell$:
\begin{quote}
\emph{The multipole densities of the light hadron --- of whatever rank, for a light hadron of whatever spin --- shift all members of an $S$-wave $\psi(2S)\otimes h$ multiplet by exactly the same amount and cannot split it.}
\end{quote}
By (b), the leading effect of any $V_\ell$ with $\ell>0$ is second order, through mixing of the $S$ wave with the $L=\ell$ partial wave of the same $j$: for $S_h=1$, $V_2$ couples the $S$ and $D$ waves in the $j=1$ sector with angular matrix element $\sqrt2/3$, giving the shift $\delta E$ of Eq.~(\ref{eq:V2secondorder}), reduced by the centrifugal $S$--$D$ gap. The shift is negative whatever the sign of $V_2$, so neglecting it biases the $\phi$ and $\omega$ masses upward, by an amount not contained in the quoted bands and not estimated here; the gluon quadrupole form factors of the $\rho$~\cite{Pefkou:2021fni} would permit a first, gluon-only estimate.

The multiplets are split only by operators that involve $\bm S_\psi$. The heavy-quark spin couples to the gluon field through chromomagnetic transitions, suppressed by $1/m_Q$, and the leading splitting arises from the interference of the chromoelectric dipole and chromomagnetic quadrupole transitions,
$H=-(\alpha/2m_Q)\,S_k \,E^a_i(D_iB_k)^a$~\cite{Voloshin:2007dx,Eides:2015dtr,Eides:2017xnt,Eides:2019tgv}.
This interaction is linear in $\bm S_\psi$, so within a multiplet of given $j$ its first-order shifts are $\delta E_J\propto\langle\bm S_\psi\!\cdot\!\bm j\rangle_J=\tfrac12\big[J(J{+}1)-S_\psi(S_\psi{+}1)-j(j{+}1)\big]$, with $\bm j=\bm S_h$ in the $S$ wave; for the nucleon this is the
$\bm S_\psi\!\cdot\!\bm s_N$ structure of Ref.~\cite{Eides:2019tgv}. Since $\sum_J(2J{+}1)\langle\bm S_\psi\!\cdot\!\bm j\rangle_J=0$, the shifts cancel in the $(2J+1)$-weighted average: the leading-order mass is the spin-weighted centroid of the multiplet, and for the $\phi$ and the $\omega$ the multiplet masses obey the interval rule, $M_2-M_1=2(M_1-M_0)$. For the nucleon the centroid,
Eq.~(\ref{eq:pccentroid}), is the calibration target, with the spin assignments $\tfrac12^-$ for $P_c(4440)$ and $\tfrac32^-$ for $P_c(4457)$ that Ref.~\cite{Eides:2019tgv} inferred from the ratio of the total widths. Since the splitting scales as $\alpha/m_Q$, the $\Upsilon$ analogues of Sec.~\ref{sec:bottom} are expected to be more nearly degenerate than the $P_c$ doublet.

\subsection{Total widths of a multiplet and the hidden-charm branching fraction}
\label{sec:multiwidth}

At leading order in $1/m_Q$ the transition potential of Eq.~(\ref{eq:Gborn}), like $\Veff$, does not involve $\bm S_\psi$~\cite{Voloshin:2007dx}, and by the theorem of Sec.~\ref{sec:theorem} all members of an $S$-wave multiplet share the wave function and the binding energy. They therefore share the $J/\psi\,h$ width of Eq.~(\ref{eq:Cdef}) up to kinematics: the member of spin $J$ and mass $M_J$ has
\begin{equation}
  \Gamma_J(J/\psi\,h)=C_J\,x,
  \label{eq:GJ}
\end{equation}
with $|\bm q|$ evaluated at $M_J$.

Experiments measure total widths. Besides $J/\psi\,h$, a hadrocharmonium state decays into open charm through charmed-meson exchange, which lies outside the multipole expansion~\cite{Eides:2015dtr,Eides:2018lqg}; the other hidden-charm modes, $J/\psi\,h\,\pi$~\cite{Eides:2015dtr} and the spin-flip $\eta_c h$, are small. With $\Gamma^{(J)}_{\rm open}$ the open-charm width of member $J$,
\begin{equation}
  \Gamma_J=C_J\,x+\Gamma^{(J)}_{\rm open},
  \qquad
  \mathcal B_J\equiv\mathcal B(J/\psi\,h)=\frac{C_J\,x}{\Gamma_J}.
  \label{eq:Gtot}
\end{equation}
Unlike $C_Jx$, $\Gamma^{(J)}_{\rm open}$ depends on $J$ through the partial waves in which each member reaches the open-charm channels~\cite{Eides:2018lqg,Eides:2019tgv}, so members with a common $J/\psi\,h$ width can have very different total widths. Since $\Gamma^{(J)}_{\rm open}\ge0$, the most restrictive member gives the model-independent bound
\begin{equation}
  x\le\min_J\frac{\Gamma_J}{C_J}.
  \label{eq:xbound}
\end{equation}

To go beyond it, $\Gamma^{(J)}_{\rm open}$ must be computed in a model of charm exchange, where the ratio between members, fixed largely by spin and partial waves, is more reliable than the absolute size~\cite{Eides:2018lqg}. We therefore write $\Gamma^{(J)}_{\rm open}=s\,\hat\Gamma^{(J)}_{\rm open}$, with $\hat\Gamma^{(J)}_{\rm open}$ computed, Eq.~(\ref{eq:Gopenhat}), and $s$ free. For a doublet the two total widths then fix both unknowns,
\begin{empheq}[box=\fbox]{equation}
  x=\frac{r\,\Gamma_{3/2}-\Gamma_{1/2}}{r\,C_{3/2}-C_{1/2}},
  \qquad
  r\equiv\frac{\hat\Gamma^{(1/2)}_{\rm open}}{\hat\Gamma^{(3/2)}_{\rm open}},
  \label{eq:xsol}
\end{empheq}
and $s=(\Gamma_{3/2}-C_{3/2}\,x)/\hat\Gamma^{(3/2)}_{\rm open}$. Only $r$ enters $x$. For $C_{1/2}\simeq C_{3/2}$ a physical solution, $x,s>0$, requires the broader member to have more open charm, by a larger factor than the ratio of the total widths: $r>\Gamma_{1/2}/\Gamma_{3/2}>1$, or the reverse. For $r\to\infty$ or $r\to0$, Eq.~(\ref{eq:xsol}) returns the bound of Eq.~(\ref{eq:xbound}).

\section{The pentaquark as hadrocharmonium: the $\psi(2S)$--$N$ system}
\label{sec:pentaquark}

This section fixes the two quarkonium numbers that every later sector inherits, $\alpha(2S)$ and $\alpha_{\rm tr}$.
The pentaquark sector is the right place to do it: it is the only sector in which the light hadron's EMT is constrained by data, and both a mass and a width are measured.
The value $\alpha(2S)\simeq17\GeVm$ of Refs.~\cite{Eides:2015dtr,Perevalova:2016dln,Eides:2017xnt,Eides:2019tgv} was fitted through model nucleon densities and inherits their model dependence; we replace that input with the dispersive nucleon GFFs and propagate their uncertainties~\cite{Cao:2024zlf,Cao:2025dkv}.
Beyond the calibration, the sector gives $\alpha(1S)$ from the $J/\psi$--$N$ scattering length (Sec.~\ref{sec:scattlen}) and a parameter-free evaluation of the $\eta_c(2S)N$ partner proposed in Ref.~\cite{Eides:2019tgv} (Sec.~\ref{sec:etac2S}).

\subsection{Inputs: the nucleon densities and the parameters of the potential}
\label{sec:Nparam}

\paragraph*{Nucleon densities.}
We take $A_N(t)$, $\mathcal{J}_N(t)$ and $\mathcal{D}_N(t)$ from the dispersive determination of Refs.~\cite{Cao:2024zlf,Cao:2025dkv}, as tabulated functions with their bands over  $0\le-t\le2.1\;{\rm GeV}^2$.
We reconstruct the nucleon scalar form factor $G_S(t)$ at spacelike $t$ dispersively from the spectral function of Ref.~\cite{Hoferichter:2012wf}, normalized to $\sigma_{\pi N}$~\cite{Hoferichter:2015hva} and carried to $-t=1.0\;{\rm GeV}^2$, so its band reflects a modeling systematic rather than a published envelope (App.~\ref{app:inputs}).
All four are extrapolated beyond the last measured point, since the densities of Eq.~(\ref{eq:dens}) are Fourier transforms over all spacelike $t$:
there the tabulation is replaced by a tripole fitted to the data, plus a fourth-order term that makes the join smooth in value and slope, and that form is used out to infinity (Sec.~\ref{sec:alphacalc}, App.~\ref{app:inputs}).

Its low-$t$ content is $\mathcal{D}_N(0)=-3.38$, $\langle r^2\rangle_A^N=0.269$~fm$^2$ and $\langle r^2\rangle_D^N=1.489$~fm$^2$, with $A_N(0)=1$ and $\mathcal{J}_N(0)=\tfrac12$ imposed exactly on every sampled curve, so that only the shapes carry uncertainty. The mass radius, $\langle r^2\rangle_{\rm mass}^N=6A_N'(0)-3\mathcal{D}_N(0)/(2m_N^2)=0.493$~fm$^2$, reproduces the $0.70$~fm quoted by Ref.~\cite{Cao:2024zlf}.
The densities we use are the static densities of Eq.~(\ref{eq:dens}) and $\sigma_N(r)$ normalized to $\sigma_{\pi N}=59\pm4$~MeV~\cite{Hoferichter:2015hva}\footnote{Refs.~\cite{Eides:2015dtr,Polyakov:2018aey} drop it as numerically small -- it changes $\alpha$ by about two percent, but it costs nothing to keep and it is not small in the strange sector.}.

\paragraph*{The coefficients $\nu$ and $g_s^2/g_c^2$.}
We adopt the values of Polyakov and Schweitzer~\cite{Polyakov:2018aey}, whose effective potential is identical to Eq.~(\ref{eq:Vgrav}):
\begin{equation}
  \nu = 1.50\pm0.10,
  \qquad
  \frac{g_s^2}{g_c^2}=1.37\pm0.37.
  \label{eq:nugs}
\end{equation}
The first is the estimate of Refs.~\cite{Eides:2015dtr,Eides:2017xnt}, used also in Refs.~\cite{Perevalova:2016dln,Panteleeva:2018ijz}; it rests on the instanton vacuum, in which the strong coupling freezes at the size of the nucleon, and on the share of the nucleon energy carried by gluons. The second covers two extremes. The frozen instanton coupling, $g_s^2/4\pi\simeq0.5$, together with the charmonium potential-model value $g_c^2/4\pi=0.5461$~\cite{Barnes:2005pb} gives $g_s^2/g_c^2\simeq1$, the value assumed in Refs.~\cite{Eides:2015dtr,Eides:2017xnt,Eides:2019tgv,Panteleeva:2018ijz}. The leading-order running coupling~\cite{Gluck:1998xa}, $g_s^2/4\pi=0.46$ at the nucleon mass against $g_c^2/4\pi=0.36$ at $m_c$ and $0.27$ at $2m_c$, gives $1.3$--$1.7$, the range reflecting the choice of the charmonium scale. Since the calibration fixes the depth of the well, $\alpha$ is proportional to $g_s^2/g_c^2$.

\paragraph*{The calibration target.}
At leading order the potential produces a single $\psi(2S)N$ level. The doublet splitting is the $\mathcal{O}(1/m_c)$ hyperfine effect of Sec.~\ref{sec:theorem}, whose first-order shifts cancel in the
$(2J+1)$-weighted average. The target is therefore the spin-weighted centroid of the LHCb doublet~\cite{LHCb:2019kea}, with the $J^P=\tfrac12^-$ and $\tfrac32^-$ assignments that Ref.~\cite{Eides:2019tgv} inferred from the ratio of the total widths,
\begin{equation}
  M_{P_c}=\frac{2\,M_{P_c(4440)}+4\,M_{P_c(4457)}}{6}=4451.6\pm3.5\;{\rm MeV},
  \label{eq:pccentroid}
\end{equation}
i.e.\ a binding energy of $172.7$~MeV below the $\psi(2S)N$ threshold. The assignments are not measured: swapping them moves the centroid by $-5.7$~MeV, but $\alpha$ responds only by about $+0.1\GeVm$.

\subsection{The chromoelectric polarizability $\alpha(2S)$}
\label{sec:alphacalc}

We build $\varepsilon_N$, $p_N$ and $\sigma_N$ from Eq.~(\ref{eq:dens}), form the potential Eqs.~(\ref{eq:Vgrav})--(\ref{eq:Vsig}), and solve the radial Schr\"odinger equation Eq.~(\ref{eq:schrod}) for the $\psi(2S)N$ system, tuning $\alpha$ so that the bound-state mass equals Eq.~(\ref{eq:pccentroid}).
The resulting state has an rms separation $\sqrt{\langle r^2\rangle}=0.45\,^{+0.06}_{-0.04}$~fm, smaller than the energy radius of the nucleon itself, $\sqrt{6A_N'(0)}=0.52$~fm:
the $\psi(2S)$ sits inside the nucleon, so the calibration is sensitive to the densities at small $r$.
A $\Sigma_c\bar D^{(*)}$ molecule is two to three times larger:
the one-boson-exchange description that reproduces the three $P_c$ masses gives rms separations of $0.9$--$1.6$~fm~\cite{Chen:2019asm}. 
This size difference is the cleanest structural distinction between the two pictures.

Eight sources are sampled simultaneously:
the four form-factor bands, $\sigma_{\pi N}$, the $P_c$ mass, and the two parameters of Eq.~(\ref{eq:nugs}).
The bands carry no covariance in $t$, so each form factor is displaced rigidly inside its envelope (see Appendix~\ref{app:inputs}).
For each draw $\alpha$ is re-tuned, and we quote the median and the $68\%$ interval of the resulting distribution. 

The calibration, with the static densities of Eq.~(\ref{eq:dens}) throughout, yields
\begin{equation}
  \alpha(2S) = 10.9\,^{+5.9}_{-4.1}\GeVm,
  \label{eq:alphanaive}
\end{equation}
with the budget
\begin{center}
\begin{tabular}{lr}
\hline\hline
source & contribution \\
\hline
nucleon input (GFF bands, $\sigma_{\pi N}$) & $+4.9/-3.5$ \\
model parameters ($\nu$, $g_s^2/g_c^2$)     & $+3.3/-3.2$ \\
$P_c$ assignment ($\alpha$ tuned to either member alone) & $+0.2/-0.1$ \\
$P_c$ mass (experiment)                     & $\pm0.07$ \\
interpolation and tail order ($n=3$ selected) & $\pm0.04$ \\
\hline
joint $68\%$ interval & $+5.9/-4.1$ \\
\hline
imposed positivity ($r_{\min}=0.10$--$0.20$~fm) & $+0.52/-0.45$ \\
\hline\hline
\end{tabular}
\end{center}
The nucleon, model and $P_c$-mass rows are the $68\%$ spread of $\alpha(2S)$ with only that group of inputs sampled and positivity imposed; the assignment and tail rows are discrete alternatives. The rows are indicative and do not add in quadrature to the joint interval.
The result is data limited:
the published GFF uncertainties dominate the budget, the extrapolation beyond $-t=2.1\;{\rm GeV}^2$ contributing about a tenth, and the $\pm27\%$ on $g_s^2/g_c^2$ is the largest model uncertainty.

With the Breit-frame $T_{00}$ instead, $\alpha(2S)|_{\rm BF}=12.5\,^{+8.2}_{-5.3}\GeVm$. The difference comes from recoil terms that weight large $t$, i.e.\ from the extrapolation, and these terms violate Eq.~(\ref{eq:admissible}) in half of the draws; we quote the static result, and every result of Secs.~\ref{sec:scattlen}--\ref{sec:etac2S} agrees in the Breit frame to $3\%$.

Reference~\cite{Polyakov:2018aey} fits the lattice $J/\psi$--$N$ potential of Ref.~\cite{Sugiura:2017vks} in closed form and extracts $\alpha(1S)$ from its volume integral. Rebuilding that fit reproduces their integrals, Eq.~(16), and their $\alpha(1S)=1.63\GeVm$, Eq.~(17). With their potential in our solver, $J/\psi$--$N$ does not bind, as they and the lattice find, while treating $\alpha(2S)$ as free gives $\alpha_{\rm crit}(2S)=7.7\GeVm$ and  $\alpha(2S)=24.2\GeVm$ at $M=4450$~MeV, against their $8\pm4$ and $24\pm12\GeVm$.

\begin{figure}[tb]
  \includegraphics[width=0.85\columnwidth]{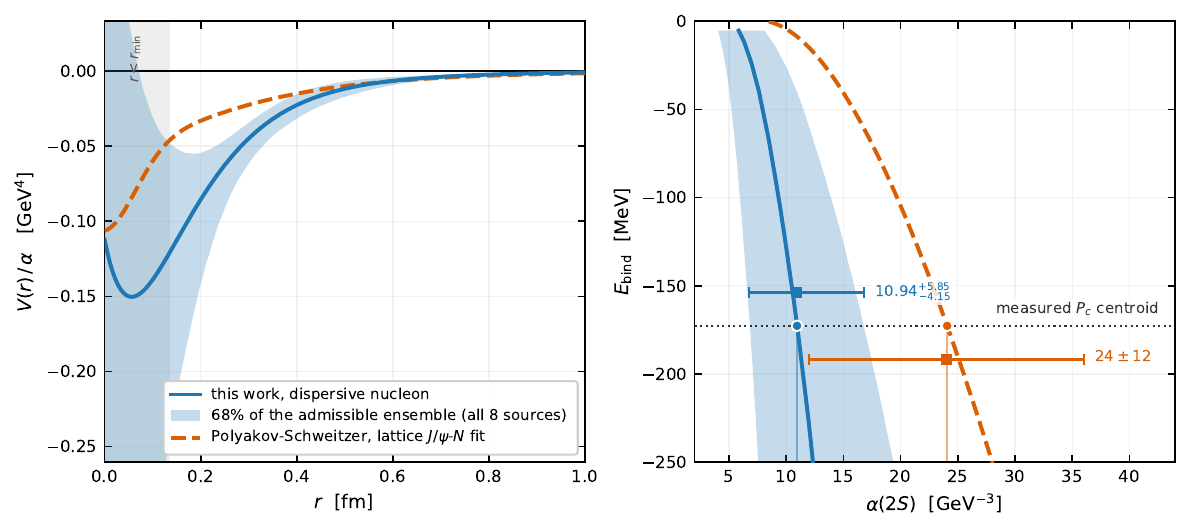}
\caption{Comparison with Ref.~\cite{Polyakov:2018aey}. Left: $V(r)/\alpha$ for the dispersive nucleon (solid: central inputs; band: $68\%$ of the admissible ensemble of Eq.~(\ref{eq:alphanaive})) and for the lattice fit of Ref.~\cite{Polyakov:2018aey} at $m_\pi=875$~MeV (dashed); the volume integrals differ only by the $\sigma_{\pi N}$ term, $4\%$. Shaded: $r<r_{\min}$. Right: binding energy of the $\psi(2S)N$ state against $\alpha(2S)$. The blue curve is the median of the admissible ensemble, so it crosses the measured $P_c$ centroid (dotted) at $\alpha(2S)$ of Eq.~(\ref{eq:alphanaive}); the circles mark the two crossings, whose ratio is $2.2$.}
  \label{fig:potcmp}
\end{figure}

The factor two between that $\alpha(2S)$ and Eq.~(\ref{eq:alphanaive}) is the nucleon input, not the mechanism (Fig.~\ref{fig:potcmp}). The two potentials have nearly the same volume integral, fixed by the sum rule, but the lattice well, from an ensemble at $m_\pi=875$~MeV, is shallower and wider: $\sqrt{\langle r_{\rm eff}^2\rangle}=1.11$~fm in the measure of their Eq.~(3), against $0.74$~fm for the dispersive nucleon at the physical point. A wider well binds less at the same strength, so it needs twice the polarizability to reach the $P_c$ centroid.

At the calibrated $\alpha$ the potential binds exactly one level, an $S$ wave, and nothing for $\ell\ge1$: the framework predicts a single $\psi(2S)N$ multiplet, the observed doublet, with no radial or parity partners. $P_c(4312)$ therefore cannot be $\psi(2S)N$, nor can $P_c(4337)$~\cite{LHCb:2021chn}.
Either could be the $\chi_{c0}N$ state of Ref.~\cite{Eides:2019tgv}: inverting the mass condition within each draw, where $g_s^2/g_c^2$ cancels, gives $\alpha(1P)/\alpha(2S)=0.71\,[0.64,0.76]$ and $0.60\,[0.53,0.69]$ respectively, both compatible with the perturbative $0.63$~\cite{Peskin:1979va,Bhanot:1979vb}, whereas $\chi_{c1}N$, $h_cN$ and $\chi_{c2}N$ would need $0.89$--$1.02$.
Only one of them can be this single $J^P=\tfrac12^+$ level, and its $1P$ partners then lie at $4.41$--$4.48$~GeV, next to the doublet; positive parity for $P_c(4312)$ or $P_c(4337)$, opposite to that of an $S$-wave $\Sigma_c\bar D$ molecule, would support this interpretation, and the parity of the doublet would test the picture as a whole.

\subsection{Open-charm widths of the doublet}
\label{sec:opencharm}

Equation~(\ref{eq:xsol}) needs one model input, the ratio $r$ of the open-charm widths of the two members. Four open-charm channels with ground-state charmed baryons lie below the doublet, $\Lambda_c\bar D$, $\Sigma_c\bar D$, $\Lambda_c\bar D^*$ and $\Sigma_c^*\bar D$, and are reached through $D$-meson exchange. Refs.~\cite{Eides:2018lqg,Eides:2019tgv} computed their widths for the bound state of Refs.~\cite{Eides:2015dtr,Eides:2017xnt}; we recompute them with the wave function of Sec.~\ref{sec:alphacalc} (Appendix~\ref{app:opencharm}).

We keep the vertices and coupling constants of Ref.~\cite{Eides:2018lqg} (its Tables~VI and~VII) and the physical masses, and in all channels regularize the exchanged $D$, of four-momentum $q_D$, by the dipole form factor
\begin{equation}
  F(q_D^2)=\Big(\frac{\Lambda^2-M_D^2}{\Lambda^2-q_D^2}\Big)^{\!2},
  \qquad
  \Lambda=M_D+\eta\,\Lambda_{\rm QCD},
  \label{eq:FF}
\end{equation}
with $\Lambda_{\rm QCD}=220$~MeV and $\eta$ of order unity~\cite{Cheng:2004ru}. We take $\eta=1.5$ and vary it over $0.5$--$3$. The numerator of $F$ is the same in all channels and cancels in $r$.

We find
\begin{equation}
  r=6.05\,^{+0.10}_{-0.45},
  \label{eq:r}
\end{equation}
close to the $6.5$ that follows from the widths of Ref.~\cite{Eides:2019tgv}. The error combines in quadrature the cutoff, $^{+0.07}_{-0.21}$, and the nucleon densities, $^{+0.07}_{-0.40}$ over the draws of Sec.~\ref{sec:alphacalc}. Over the range of $\eta$ the absolute widths change by two orders of magnitude, but those of the two members change alike; this is why only $r$ is used and $s$ is fitted.
The ratio is large because $\Lambda_c\bar D$ and $\Sigma_c\bar D$, $45\%$ of the open charm of $P_c(4440)$, are reached in the $S$ wave only from $J=\tfrac12$~\cite{Eides:2019tgv}; from $J=\tfrac32$ they need a $D$ wave and are negligible (Appendix~\ref{app:opencharm}). The rest of the open charm of $P_c(4440)$, and $87\%$ of that of $P_c(4457)$, is $\Lambda_c\bar D^*$, whose width is itself $3.8$ times larger for $J=\tfrac12$; the remaining $13\%$ of $P_c(4457)$ is $\Sigma_c^*\bar D$. Hence $r$ lies well above $\Gamma_{1/2}/\Gamma_{3/2}=3.2$, as Eq.~(\ref{eq:xsol}) requires.

\subsection{The transition polarizability from the $P_c$ widths}
\label{sec:alphatrN}

At the mass of each member, Eq.~(\ref{eq:Gexact}) gives the common $J/\psi N$ partial width of Eq.~(\ref{eq:GJ}),
\begin{equation}
  \Gamma_J\big(P_c\to J/\psi\,N\big)=C_J\,x,
  \qquad C_{1/2}\simeq C_{3/2}\simeq1.54\;{\rm GeV},
  \label{eq:GammaN}
\end{equation}
at the central inputs. $C_J$ contains no free parameter and varies by only about $6\%$ over the input uncertainties. At fixed $M$ the wave function at the decay momentum depends only weakly on $\alpha$ and on the nucleon densities.
The measured total widths are~\cite{LHCb:2019kea}
\begin{equation}
  \Gamma_{1/2}\equiv\Gamma_{P_c(4440)}=20.6\pm4.9\,^{+8.7}_{-10.1}\;{\rm MeV},
  \qquad
  \Gamma_{3/2}\equiv\Gamma_{P_c(4457)}=6.4\pm2.0\,^{+5.7}_{-1.9}\;{\rm MeV}.
  \label{eq:Gdoublet}
\end{equation}
The narrower member sets the bound of Eq.~(\ref{eq:xbound}),
\begin{equation}
  \frac{\alpha_{\rm tr}}{\alpha(2S)}\le\sqrt{\frac{\Gamma_{3/2}}{C_{3/2}}}=0.065\,^{+0.026}_{-0.016},
  \label{eq:atrbound}
\end{equation}
which holds for any open-charm dynamics. 

With $r$ from Sec.~\ref{sec:opencharm}, fitting Eq.~(\ref{eq:Gtot}) to the two widths of Eq.~(\ref{eq:Gdoublet}), with $x,s\ge0$, gives
\begin{empheq}[box=\fbox]{equation}
  \frac{\alpha_{\rm tr}}{\alpha(2S)}=0.048\,^{+0.037}_{-0.048},
  \qquad
  \alpha_{\rm tr}=0.53\,^{+0.40}_{-0.53}\,({\rm widths})\,^{+0.28}_{-0.20}\,(\alpha)\GeVm .
  \label{eq:atrN}
\end{empheq}
The lower edge reaches zero: the widths alone do not exclude $x=0$, although the observation of both states in $J/\psi\,p$ does. The doublet therefore determines $x$ only weakly, and the bound of Eq.~(\ref{eq:atrbound}) remains the firmer statement.

In absolute terms, Eq.~(\ref{eq:atrN}) lies below the two phenomenological extractions of the same quantity from $\psi'\to J/\psi\,\pi\pi$ with the $\pi\pi$ final-state interaction included, $\alpha_{\rm tr}=1.18\pm0.05\GeVm$~\cite{Wu:2024xwy}  and $1.44\pm0.02 \GeVm$~\cite{Chen:2019hmz}; both are moduli, since the dipion data do not fix the sign. The same fit without the final-state interaction gives $2.37\GeVm$~\cite{Chen:2019hmz}, close to the $\alpha_{\rm tr}\simeq2\GeVm$ of Ref.~\cite{Voloshin:2007dx}. Expressed through the bound, Eq.~(\ref{eq:atrbound}), they require $\alpha(2S)\ge18$ and $22\GeVm$ respectively. The value $\alpha_{\rm tr}\simeq2\GeVm$ of Ref.~\cite{Voloshin:2007dx} would require $\alpha(2S)\ge31\GeVm$.

The branching fractions follow from Eq.~(\ref{eq:Gtot}):
\begin{equation}
  \mathcal B\big(P_c(4440)\to J/\psi\,p\big)=0.17\,^{+0.37}_{-0.17},
  \qquad
  \mathcal B\big(P_c(4457)\to J/\psi\,p\big)=0.56\,^{+0.44}_{-0.56},
  \label{eq:BPc}
\end{equation}
with errors from the measured widths. The lower edges reach zero for the same reason as in Eq.~(\ref{eq:atrN}), and the upper edge for $P_c(4457)$ is the physical limit. Hidden charm is about half of the $P_c(4457)$ width and a sixth of the $P_c(4440)$ width, close to the $0.68$ and $0.25$ of Ref.~\cite{Eides:2019tgv}. This is the pattern expected for hadrocharmonium, where the $\bar cc$ pair is compact, rather than for molecular states~\cite{Eides:2019tgv}.
The GlueX upper limits, $\mathcal B<2.3\%$--$4.6\%$ at $90\%$~CL from $\gamma p\to J/\psi\,p$~\cite{GlueX:2019mkq}, lie an order of magnitude below the central values, but within the errors. They assume vector-meson dominance for the $\gamma p\,P_c$ coupling and $J^P=\tfrac32^-$ for all three states, so a model-independent measurement of either branching fraction would test the doublet interpretation directly.

\subsection{$\alpha(1S)$ from the $J/\psi$--$N$ scattering length}
\label{sec:scattlen}

Every constraint so far is fixed through the $P_c$ binding or width. Neither of them tests the potential where the answer is known independently.
The $J/\psi$--$N$ scattering length does, and it mirrors Sec.~\ref{sec:alphacalc}, but instead of fixing $\alpha(2S)$ from the measured mass, we fix here $\alpha(1S)$ from the $J/\psi$--$N$ scattering length. The potential is the same $V(r)$, from the same nucleon densities with the same $\nu$ and $g_s^2/g_c^2$, with $\alpha(2S)\to\alpha(1S)$ and
$\mu_{2S}\to\mu_{1S}$.

We solve the radial Schr\"odinger equation at zero energy, and read the scattering length off the asymptote $u\to C\,(r-a)$, which is exact once $V$ has died away.
This defines a monotonic $a(\alpha(1S))$, diverging where the first bound state appears, and two numbers follow from it:
the divergence marks $\alpha_{\rm crit}(1S)$, the smallest polarizability that binds $J/\psi N$, while solving $a(\alpha(1S))$ for an externally determined $a$ gives $\alpha(1S)$ itself.
We use $k\cot\delta_0=-1/a$, so that $a<0$ means attraction without a bound state, while the lattice literature quotes $a_{\rm lat}=-a$.

For the smallest polarizability needed for a bound state we have
\begin{equation}
  \alpha_{\rm crit}(1S)=5.2\pm1.7\GeVm.
  \label{eq:acrit1S}
\end{equation}
Lattice QCD at near-physical pion mass, $m_\pi=146$~MeV, finds the $N$--$J/\psi$ interaction attractive at all distances yet too weak to bind~\cite{Lyu:2024ttm}. That is the regime $a<0$, and the same calculation says how far from binding it is: $a_{\rm lat}=0.38(4)(^{+0}_{-3})$~fm for $S=\tfrac12$ and $0.30(2)(^{+0}_{-2})$~fm for $S=\tfrac32$. We propagate the statistical errors; the systematics are one-sided and can only lower $a_{\rm lat}$, hence only lower $\alpha(1S)$. Folding them in as an asymmetric error moves $\alpha(1S)$ and Eq.~(\ref{eq:ratio21}) by less than one percent, far inside the uncertainty quoted. Inverting $a(\alpha(1S))$ gives
\begin{empheq}[box=\fbox]{equation}
  \alpha(1S)=2.27\,^{+0.65}_{-0.66}\GeVm \quad [S=\tfrac12],
  \qquad
  1.98\,^{+0.57}_{-0.58}\GeVm \quad [S=\tfrac32],
  \label{eq:alpha1S}
\end{empheq}
consistent with the $1.6\pm0.8\GeVm$ that Ref.~\cite{Polyakov:2018aey} extracts from the lattice $J/\psi$--$N$ potential. The polarizability of the $J/\psi$ falls short of what is needed to bind it to the nucleon, which is why the $P_c$ are $\psi(2S)$--$N$ and not $J/\psi$--$N$ bound states~\cite{Eides:2015dtr,Perevalova:2016dln}.

Equation~(\ref{eq:Vgrav}) carries no spin dependence, so the two channels are two fits of the same $V(r)$ to spin-resolved data; the $13\%$ spread between them measures the spin-dependent physics the multipole potential omits, and it is well inside the errors quoted. The soft-gluon estimate of Ref.~\cite{Wu:2024xwy}, with the same spin-independent mechanism, gives $a_{J/\psi N}\lesssim-0.16$~fm, which through our potential becomes the lower bound $\alpha(1S)\gtrsim1.21\GeVm$ and Eq.~(\ref{eq:alpha1S}) satisfies it. For $\alpha(1S)$ the GFF bands, which dominate the error on $\alpha(2S)$, are nearly irrelevant.

The following ratio is better determined than $\alpha(2S)$ itself, because $g_s^2/g_c^2$, which contributes $27\%$ to each polarizability, drops out of it exactly,
\begin{empheq}[box=\fbox]{equation}
  \frac{\alpha(2S)}{\alpha(1S)}=5.0\,^{+1.7}_{-1.3} \quad [S=\tfrac12],
  \qquad
  5.7\,^{+2.0}_{-1.5} \quad [S=\tfrac32].
  \label{eq:ratio21}
\end{empheq}

\subsection{The $\eta_c(2S)N$ partner}
\label{sec:etac2S}

The chromoelectric dipole operator acts on the spatial wave function of the $\bar cc$ pair and not on the heavy-quark spins, so at leading order in $1/m_c$ the polarizability is the same for the two members of a heavy-quark spin multiplet: $\alpha(\eta_c(2S))=\alpha(\psi(2S))$~\cite{Voloshin:2007dx,Eides:2019tgv}. The calibration of Eq.~(\ref{eq:alphanaive}) therefore describes the $\eta_c(2S)N$ system with no new parameter.
The same argument led Ref.~\cite{Eides:2019tgv} to an $\eta_c(2S)N$ state at $4401$~MeV with $J^P=\tfrac12^-$.
Here it is evaluated with the recalibrated input and its uncertainties and gives
\begin{empheq}[box=\fbox]{equation}
  M\big(\eta_c(2S)N\big)=4404\pm3\;{\rm MeV},
  \qquad J^P=\tfrac12^- ,
  \qquad \text{channel } \eta_c\,p .
  \label{eq:etac2SN}
\end{empheq}
The precision of three MeV from an $\alpha$ known to $40\%$ comes from a near-exact cancellation:
calibration and prediction share $\alpha$ within each draw, and what survives is essentially $M_{P_c}$ displaced by the threshold splitting $m_{\psi(2S)}-m_{\eta_c(2S)}=48.3$~MeV.

The same spin independence fixes the $\eta_c N$ part of the width.
We call the predicted pentaquark $P_c(4404)$.
Its width has three parts: the decays of the bound state into $\eta_c N$ and into open charm, and the decay of the $\eta_c(2S)$ core itself, which enters in full with the free width $\Gamma(\eta_c(2S))=11.6\pm1.4$~MeV~\cite{ParticleDataGroup:2026mpi} (for $P_c(4440)$ the corresponding $\Gamma(\psi(2S))=293$~keV is negligible). The two states share the binding energy and the wave function and differ only in the decay kinematics, so Eq.~(\ref{eq:GJ}) gives $\Gamma(\eta_c N)=0.98\,C_{1/2}\,x=3.5$~MeV at the central $x$ of Eq.~(\ref{eq:atrN}), and at most $11$~MeV within its error.
The open-charm width is not computed here: $\Lambda_c\bar D^*$ proceeds through $D$ exchange with an $\eta_c(2S)D\bar D^*$ vertex, but $\Lambda_c\bar D$ requires $D^*$ exchange. Without open charm, the total is $15$~MeV. If $P_c(4404)$ had the $\eta_c N$ fraction of its $J^P$ partner $P_c(4440)$, its bound-state width would be $0.98\,\Gamma_{\rm exp}(P_c(4440))$, independent of $x$, and the total $32\,^{+10}_{-11}$~MeV. Hence
\begin{empheq}[box=\fbox]{equation}
  \Gamma\big(P_c(4404)\big)\simeq15\text{--}32\;{\rm MeV}.
  \label{eq:etac2Sobs}
\end{empheq}

The prediction is untested.
The only study of the $\eta_c\,p$ spectrum, by LHCb in $\Lambda_b\to\eta_c\,p\,K^-$, searched for $P_c(4312)$ and found no evidence~\cite{LHCb:2020kkc}, and no dedicated search near $4404$~MeV was made.
That no state was seen there in $J/\psi\,p$~\cite{LHCb:2019kea} is expected, since $P_c(4404)\to J/\psi\,N$ requires a heavy-quark spin flip.
The mass alone would not identify the state: a narrow $\Sigma_c^*\bar D$ molecule is predicted at $4379$~MeV~\cite{Chen:2019asm}, with hints of it in the $J/\psi\,p$ data~\cite{Du:2019pij}, just below the $\Sigma_c^*\bar D$ threshold at $\simeq4385$~MeV and $25$~MeV below $P_c(4404)$.
The decay channels separate them: the molecule, with $J^P=\tfrac32^-$, reaches $J/\psi\,p$ in $S$ wave and $\eta_c\,p$ only in $D$ wave, while $P_c(4404)$, with $J^P=\tfrac12^-$, reaches $\eta_c\,p$ in $S$ wave and $J/\psi\,p$ only through the spin flip.
A state near $4400$~MeV seen in $\eta_c\,p$ but not in $J/\psi\,p$ would therefore point to $P_c(4404)$.

\section{The tetraquark as hadrocharmonium with hidden strangeness:
the $\psi(2S)$--$\phi$ system}
\label{sec:input}

With the polarizability fixed in Sec.~\ref{sec:pentaquark}, this section carries the same $\alpha$ to the $\psi(2S)$--$\phi$ bound states of Ref.~\cite{Panteleeva:2018ijz}. The monopole densities for $\phi$ have four unmeasured parameters and there is one measured mass, which constrains none of them individually (Sec.~\ref{sec:states}). What the sector delivers is a correlation: the $(\Gamma,M)$ pairs collapse onto a narrow locus (Sec.~\ref{sec:locus}), which selects one of the seven LHCb structures (Sec.~\ref{sec:states}), tests Eq.~(\ref{eq:atrN}) through the bound $\mathcal B_\phi\le1$, and predicts the $J/\psi\,\phi$ branching fraction. The $\phi$ sector is also where the quark-mass term of the anomaly, a two-percent effect on $\alpha$ for the nucleon, becomes a leading effect. The $\psi(2S)$--$\omega$ system, to which the same machinery applies with fewer unknowns and a weaker scalar force, closes the section (Sec.~\ref{sec:omega}).

\subsection{Inputs: the $\phi$-meson densities and model parameters}
\label{sec:input_num}
\paragraph*{$\phi$-meson densities.}
Nothing is known about the form factors of the $\phi$, so we parametrize each of them by an $n$-pole,
\begin{equation}
  F(t)=\frac{F(0)}{(1-t/\Lambda^2)^{\,n}},
  \qquad \langle r^2\rangle=\frac{6n}{\Lambda^2}.
  \label{eq:npole}
\end{equation}
As the baseline we take the tripole for all three form factors,
\begin{equation}
  A_\phi(t)=\frac{1}{(1-t/\Lambda_A^2)^3},\quad
  \mathcal{D}_\phi(t)=\frac{\Dphi}{(1-t/\Lambda_D^2)^3},\quad
  G_S(t)=\frac{\sigs}{(1-t/\Lambda_S^2)^3},
  \label{eq:tripole}
\end{equation}
with $\langle r^2\rangle_i=18/\Lambda_i^2$, $A_\phi(0)=1$ fixed by the EMT normalization and $G_S(0)=\sigs$ by the Feynman--Hellmann theorem. The densities, Eq.~(\ref{eq:dens}) with $A_h=A_\phi$ and $\mathcal{D}_h=-\mathcal{D}_\phi=-4\mathcal{D}_0^{BF}$, are then analytic, and the sum rules of Sec.~\ref{sec:densities} hold identically. The shape is untested for the $\phi$, so we treat it as a systematic: varying the power over $n=2\ldots6$ at fixed radii moves the width of Eq.~(\ref{eq:Gamma4294}) by $+7.8/-1.4\%$.

The three radii and $\Dphi$ have no source of any kind and are scanned:
\begin{align}
  \rA &\in [0.08,0.55]\;{\rm fm}^2, &
  \rD &\in [0.06,0.65]\;{\rm fm}^2, \nonumber\\
  \rS &\in [0.06,0.55]\;{\rm fm}^2, &
  \Dphi &\in [0.02, 8.0].
  \label{eq:box}
\end{align}
$\Dphi$ is positive because a mechanically stable $\phi$, with positive pressure in its core, has $\mathcal D_0^{\rm BF}(0)>0$ (Refs.~\cite{Panteleeva:2023evj} and App.~\ref{app:multipole}).

\paragraph*{The $\alpha(2S)$, $g_s^2/g_c^2$ and $\nu$.}
$\alpha(2S)=10.9\,^{+5.9}_{-4.1}\GeVm$ and $\alpha_{\rm tr}/\alpha=0.048\,^{+0.037}_{-0.048}$ are taken from Eqs.~(\ref{eq:alphanaive}) and~(\ref{eq:atrN}). The calibration fixes only the strength $\alpha\,g_c^2/g_s^2$, with $g_s$ at the nucleon scale; at the $\phi$ it is rescaled by the ratio of the two light-hadron values of $g_s^2/g_c^2$, in which $g_c$ cancels. The frozen instanton coupling gives $g_s^2/g_c^2\simeq1$ at the $\phi$, as for the nucleon and as assumed in Ref.~\cite{Panteleeva:2018ijz}; the leading-order coupling~\cite{Gluck:1998xa}, $g_s^2/4\pi=0.43$ at $m_\phi$, gives $1.2$--$1.6$ against the charmonium values of Sec.~\ref{sec:Nparam}. We take $g_s^2/g_c^2=1.20\pm0.40$, which covers both, and scale the potential by the ratio of the central values, $1.37/1.20=1.14$. The error is not propagated separately: the uncertainty of $g_c$ is already in that of $\alpha$ and would be counted twice.

The coefficient $\nu=1+\xi_s b\,g_s^2/(8\pi^2)$ contains the fraction $\xi_s$ of the hadron energy carried by gluons, so $\nu-1$ scales as $\xi_s g_s^2$. At the $\phi$, $g_s^2$ is smaller than at the nucleon by $1.20/1.37=0.88$, while $\xi_s$ is unknown. On the lattice at $m_\pi\simeq450$~MeV the gluon momentum fraction of the $\rho$ is $1.13\pm0.14$ times that of the nucleon~\cite{Pefkou:2021fni}, a ratio independent of how $\xi_s$ is identified with the momentum fraction~\cite{Ji:1995sv}. A ratio between $1$ and $1.13$ gives $\nu_\phi=1.44$--$1.50$, the upper value being that of Ref.~\cite{Panteleeva:2018ijz}; half the nucleon value, allowing for the heavier strange quarks, gives $1.22$. We take $\nu_\phi=1.35\pm0.15$, which spans this range.

\paragraph*{The sigma term.}
Equation~(\ref{eq:G2}) requires $\sigs=\sum_q m_q\langle\phi|\bar qq|\phi\rangle$, which is not measured. By the Feynman--Hellmann theorem it is the response of the mass to the quark masses, $\sigs=\sum_q m_q\,\partial m_\phi/\partial m_q$. Three routes bracket the valence part: (i) the $q\bar q$-core slope $c_1=0.505(3)$~GeV$^{-1}$~\cite{Sun:2015enu}, evaluated at $m_{\eta_s}=688.5(2.2)$~MeV~\cite{Dowdall:2013rya}, gives $239$~MeV and reproduces $m_\phi$ to $1.5\%$; (ii) the vector-nonet secant $(m_\phi-m_\rho)/(m_s-\hat m)=2.71$, with the $\overline{\rm MS}$ masses at $2$~GeV~\cite{ParticleDataGroup:2026mpi}, gives $m_s\,\partial m_\phi/\partial m_s=254$~MeV; (iii) the direct lattice $\langle H_m\rangle$ of Ref.~\cite{Yang:2014xsa}, read at $m_q^R=m_s$, gives $187$~MeV. Their span is $[187,254]$~MeV. The disconnected loops, omitted by all three, add with the same sign and are bounded at a few tens of MeV~\cite{Yang:2014xsa}; including them as $+25$ to $+55$~MeV gives $[212,309]$~MeV,
\begin{equation}
  \sigs = 260\pm48\;{\rm MeV}\;\simeq\;0.25\,m_\phi .
  \label{eq:sigs}
\end{equation}
Consistently with the one-loop $b$ of Eq.~(\ref{eq:Vgrav}), $\gamma_m$ is dropped in Eq.~(\ref{eq:G2}) (Sec.~\ref{sec:pot}); keeping it would multiply $\sigs$ by $1+\gamma_m=1.26$ at $2$~GeV~\cite{Yang:2014xsa}.

\subsection{The $(\Gamma,M)$ locus}
\label{sec:locus}

At each point of the box, Eq.~(\ref{eq:box}), the monopole densities of Eq.~(\ref{eq:dens}) are built, the radial equation Eq.~(\ref{eq:schrod}) is solved for the $\psi(2S)\phi$ ground state, and the resulting wave function is put into Eq.~(\ref{eq:Gexact}) at the ratio $\alpha_{\rm tr}/\alpha$ of Eq.~(\ref{eq:atrN}): every point gives one pair $(\Gamma,M)$, see Appendix~\ref{app:num}. Points whose densities violate Eq.~(\ref{eq:admissible}) are discarded.

\begin{figure}[t]
  \includegraphics[width=0.5\columnwidth]{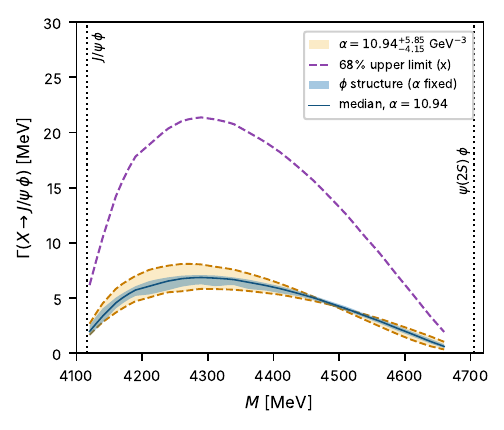}
\caption{The $(\Gamma,M)$ locus: the box of Eq.~(\ref{eq:box}) scanned with the mass free,
at $\sigs=260$~MeV, $\nu_\phi=1.35$ and $\alpha(2S)=10.9\GeVm$. \emph{Solid}: the median width of the box points at each mass. \emph{Blue band}: the $68\%$ spread of the box. \emph{Orange band, dashed edges}: the medians of the same sweep repeated at the envelope of Eq.~(\ref{eq:alphanaive}), $\alpha=6.79$ and $16.79\GeVm$. All widths are at the central $\alpha_{\rm tr}/\alpha=0.048$ of Eq.~(\ref{eq:atrN}). \emph{Purple dashed}: the median times $3.1$, the $68\%$ upper limit of $x$.}
\label{fig:GM}
\end{figure}

Figure~\ref{fig:GM} shows every bound state found this way. The $(\Gamma,M)$ pairs collapse onto a narrow locus, rising from zero at the $J/\psi\,\phi$ threshold as $\Gamma\propto|\bm q|$, peaking at $6.9$~MeV near $4.28$~GeV, and falling to zero at the $\psi(2S)\phi$ threshold as $\Gamma\propto\sqrt{-E_{\rm bind}}$. The normalization of the locus is not fixed: every point scales with $x=(\alpha_{\rm tr}/\alpha)^2$, and within the error of Eq.~(\ref{eq:atrN}) all widths can be up to $3.1$ times larger, as the purple dashed line in the figure shows. 

Suppose one of the seven $J/\psi\,\phi$ structures is the $\psi(2S)\phi$ bound state. The best candidate is the one at $4294$~MeV, which has the largest implied $J/\psi\,\phi$ fraction (Sec.~\ref{sec:states}).
Its mass is then imposed: at each draw of the remaining inputs, $\rA$ is solved for, and the width is evaluated there. Over this ensemble the sector's output is the coefficient of Eq.~(\ref{eq:Cdef}),
\begin{empheq}[box=\fbox]{equation}
  \Gamma\big(J/\psi\,\phi;\,4294\big)=C_\phi\,x,
  \qquad
 C_\phi=2.83\,^{+0.44}_{-0.38}\;{\rm GeV},
  \label{eq:Gamma4294}
\end{empheq}
which gives $\Gamma=6.6\,^{+1.0}_{-0.9}$~MeV at the central $x$ of Eq.~(\ref{eq:atrN}) and $\Gamma\le12$~MeV at the model-independent bound of Eq.~(\ref{eq:atrbound}). The budget, quoted for the width at the central $x$:
\begin{center}
\begin{tabular}{lr}
\hline\hline
source & contribution [MeV] \\
\hline
$\phi$ structure at central $\alpha$, $\sigs$ (about its median, $6.5$~MeV)         & $+0.5/-0.8$ \\
$\alpha=10.9\,^{+5.9}_{-4.1}\GeVm$ (envelope edges)   & $+1.0/-0.8$ \\
$\sigs=260\pm48$~MeV                                  & $+0.1/-0.1$ \\
\hline
$68\%$ of the joint scan          & $+1.0/-0.9$ \\
\hline
$\nu_\phi=1.35\pm0.15$, held fixed in the scan        & $+0.3/-0.3$ \\
form-factor shape, $n=2\ldots6$, also held fixed                 & $+0.5/-0.1$ \\
\hline\hline
\end{tabular}
\end{center}
The normalization $x$ itself, which the doublet determines only as the bound of Eq.~(\ref{eq:atrbound}) (Sec.~\ref{sec:alphatrN}), and which is not included in the table, dominates the total uncertainty. The measured \emph{total} width, $53\pm7$~MeV, lies above the width at any allowed $x$, as it should, since the model gives only a partial width: at the central $x$ the $J/\psi\,\phi$ channel carries $12\%$ of it, and the rest must go to other channels, such as $D_s^{(*)}\bar D_s^{(*)}$, whose thresholds lie below, as open charm does for the $P_c$.

\subsection{Where the seven LHCb structures sit}
\label{sec:states}

Seven structures have been seen in $J/\psi\,\phi$~\cite{LHCb:2021uow}, and Table~\ref{tab:seven} confronts each with the $\psi(2S)\phi$ assignment. A direct width comparison tests nothing: the model gives the $J/\psi\,\phi$ partial width, the data only total widths, and every prediction lies below the corresponding measurement. What can be compared is the branching fraction each assignment would imply, $\mathcal B=\Gamma^{J/\psi\phi}_{\rm model}/\Gamma^{\rm tot}$. The absolute fractions move with $x$, under which they all scale together, with the measured totals and with the unknown $\phi$ inputs, but the ranking does not: $\chi_{c1}(4274)$ stays first under every variation, never by less than a factor of $1.3$ over the runner-up, $\chi_{c0}(4500)$.

\begin{table}[tb]
\caption{The seven $J/\psi\,\phi$ structures of Ref.~\cite{LHCb:2021uow} confronted with the $\psi(2S)\phi$ assignment: measured mass and total width; the model $J/\psi\,\phi$ partial width, from the mass-imposed ensemble of Eq.~(\ref{eq:Gamma4294}) at each mass, where $\rA$ is solved for as there; near either threshold about half the draws have no solution inside the box of Eq.~(\ref{eq:box}) and are dropped; and the branching fraction the assignment would imply, formed from the central values at the central $x$ of Eq.~(\ref{eq:atrN}). LHCb quote $J^P$; $C=+1$ for every $J/\psi\,\phi$ structure fixes the $J^{PC}$ column.}
\label{tab:seven}
\begin{ruledtabular}
\begin{tabular}{lccccc}
state & $J^{PC}$ & $M$~[MeV] & $\Gamma^{\rm tot}$~[MeV]
      & $\Gamma^{J/\psi\phi}_{\rm model}$~[MeV] & implied $\mathcal{B}$\\
\hline
$\chi_{c1}(4140)$ & $1^{++}$ & $4118\pm11\,^{+19}_{-36}$ & $162\pm21\,^{+24}_{-49}$ & $0.96\,[0.81,1.17]$ & $0.6\%$\\
$X(4150)$         & $2^{-+}$ & $4146\pm18\pm33$          & $135\pm28\,^{+59}_{-30}$ &$3.9\,[3.3,4.7]$ & $2.9\%$\\
$\chi_{c1}(4274)$ & $1^{++}$ & $4294\pm4\,^{+3}_{-6}$    & $53\pm5\pm5$            & $6.6\,[5.7,7.6]$ & $12\%$\\
$\chi_{c0}(4500)$ & $0^{++}$ & $4474\pm3\pm3$            & $77\pm6\,^{+10}_{-8}$   & $4.7\,[4.4,4.8]$ &$6.1\%$\\
$X(4630)$         & $1^{-+}$ & $4626\pm16\,^{+18}_{-110}$& $174\pm27\,^{+134}_{-73}$& $1.4\,[1.1,1.7]$  &$0.8\%$\\
$\chi_{c1}(4685)$ & $1^{++}$ & $4684\pm7\,^{+13}_{-16}$  & $126\pm15\,^{+37}_{-41}$& $0.31\,[0.17,0.46]$   & $0.2\%$\\
$\chi_{c0}(4700)$ & $0^{++}$ & $4694\pm4\,^{+16}_{-3}$   & $87\pm8\,^{+16}_{-6}$   & $0.16\,[0.09,0.25]$   & $0.2\%$\\
\end{tabular}
\end{ruledtabular}
\end{table}

One constraint applies to all seven at once: on the whole solution set the potential supports exactly one $S$-wave level, with no radial or orbital partners, so at most one structure can be the $\psi(2S)\phi$ state. The framework ranks them, and $\chi_{c1}(4274)$ requires the largest fraction. Within hadrocharmonium a large fraction is also what is expected: the rest of the width is open charm, from the same charmed-meson exchange as for the $P_c$ (Sec.~\ref{sec:opencharm}), so $\mathcal B_\phi$ should be comparable to the pentaquark's. That comparison is independent of $x$,
\begin{empheq}[box=\fbox]{equation}
  \frac{\mathcal B\big(\chi_{c1}(4274)\to J/\psi\,\phi\big)}
       {\mathcal B\big(P_c(4440)\to J/\psi\,p\big)}
  =\frac{C_\phi}{C_{1/2}}\,
   \frac{\Gamma_{P_c(4440)}}{\Gamma_{\chi_{c1}(4274)}}
  =0.71\,[0.62,0.83]
  \label{eq:Bratio}
\end{empheq}
at the central measured totals, with the joint-scan interval of $C_\phi$ (all errors propagated: $0.72\,[0.33,1.14]$). Only the $\chi_{c1}(4274)$ assignment gives a ratio of order one ($\chi_{c0}(4500)$ would give $0.35$), so it is the $\psi(2S)\phi$ candidate, with the $J/\psi\,\phi$ branching fraction of Table~\ref{tab:seven}. If $\chi_{c1}(4274)$ is the $\psi(2S)\phi$ state, it does not come alone: the same level carries a $0^{++}$ and a $2^{++}$ partner within tens of MeV with the same $J/\psi\,\phi$ partial width, and with spacings obeying the interval rule $M_2-M_1=2(M_1-M_0)$ of Sec.~\ref{sec:theorem}.

The triplet also has an $\eta_c(2S)\phi$ partner, with $J^{PC}=1^{+-}$: since $\alpha$ does not depend on the heavy-quark spin (Sec.~\ref{sec:etac2S}), the $\phi$ potential binds the $\eta_c(2S)$ just as it binds the $\psi(2S)$. Having spin zero, the $\eta_c(2S)$ is not shifted by the hyperfine interaction, so the state lies about $47$~MeV below the unsplit centroid of the triplet, at about $4247$~MeV if $\chi_{c1}(4274)$ sits at the centroid. It decays into $\eta_c\,\phi$ with a width of $7.2\,[6.3,8.1]$~MeV at the central $x$. As for the $\eta_c(2S)N$ state (Sec.~\ref{sec:etac2S}), the total width is larger: the free width of the $\eta_c(2S)$, $11.6$~MeV, enters in full, and open-charm decays, not computed here, come on top.

A cross-check rather than a constraint: $\mathcal B_\phi\le1$, i.e.\ Eq.~(\ref{eq:Gamma4294}) saturated by the measured width, gives $\alpha_{\rm tr}/\alpha\le0.137\,^{+0.017}_{-0.014}$, or $\alpha_{\rm tr}\le1.5\GeVm$. The pentaquark bound, Eq.~(\ref{eq:atrbound}), is twice as strong, so this one cannot fail once that holds; its value lies in its independence --- a different light hadron, EMT input scanned rather than measured, a different threshold and experiment, with only the framework and (weakly) $\alpha$ in common.

Four $\phi$ parameters face one datum, so the sector determines none of them individually: with $M=4294$~MeV imposed, the surviving points cover the whole scanned range of $\rD$, $\rS$, $\Dphi$, $\sigs$ and $\alpha$; only $\rA$ is restricted, and from above,
\begin{equation}
  \rA < 0.32\;{\rm fm}^2 ,
  \label{eq:rAbound}
\end{equation}
so the $\phi$ cannot be larger than $r_A\simeq0.57$~fm.

The quark-mass term of the anomaly, dropped in all previous work in this formulation, is not a small correction for the $\phi$: removing $\Vsig$ lowers the mass of every $\psi(2S)\phi$ state at $4294$~MeV by $181$~MeV at the median point, $108$--$412$~MeV over the central $68\%$. The effect is on the mass, not on the width: at fixed mass the width moves only by $0.6$~MeV.

\subsection{The $\psi(2S)$--$\omega$ system}
\label{sec:omega}

The same machinery applies to the $\psi(2S)$--$\omega$ system decaying to $J/\psi\,\omega$, with thresholds $m_{J/\psi}+m_\omega=3879.6$ and $m_{\psi(2S)}+m_\omega=4468.8$~MeV~\cite{ParticleDataGroup:2026mpi}. Nothing is known about the GFFs of the $\omega$, so we take them from the $\rho$: the two are the same state up to isospin, and their masses differ by $7$~MeV, so their structure should be nearly identical. Three $\omega$ inputs are then anchored, each evaluated at its central value and at both ends of its error. For the $A$-radius we take $\rAo=0.21\pm0.05$~fm$^2$~\cite{Abidin:2008ku,Freese:2019bhb,Sun:2020wfo} with the same definition $\langle r^2\rangle_A=6A'(0)$. For the sigma term, evaluating the nonet slope of Sec.~\ref{sec:input_num} at the light end gives a valence part of only $9$~MeV, and the sea, bounded by a few tens of MeV in vector mesons~\cite{Yang:2014xsa}, dominates the rest; for the full flavour sum we take $\sigo=40\pm15$~MeV $\simeq0.05\,m_\omega$, a fraction five times smaller than for the $\phi$, so that $\Vsig$ is here a correction. Its radius is fixed at $\rSo=0.70$~fm$^2$, the scale of the pion scalar radius~\cite{Colangelo:2001df,Yndurain:2005gb}. It is not varied because it cannot matter: $\sigma_\omega$ is only 5\% of $m_\omega$, so dropping $V_\sigma$ altogether shifts the mass by 6 MeV. For $\nu_\omega=1.50\pm0.10$ and $g_s^2/g_c^2$ we take the nucleon values of Eq.~(\ref{eq:nugs}), so that the $\omega$ potential has the normalization of the nucleon one. The gluon momentum fractions of the $\rho$ and the nucleon agree on the lattice within the uncertainty of their ratio, $1.13\pm0.14$ (Sec.~\ref{sec:input_num}), and equal couplings are the frozen-coupling prescription. At leading order the coupling would instead be $13\%$ larger at $m_\omega$ than at $m_N$, which would weaken the potential by $12\%$, well inside the envelope of $\alpha$ propagated below. The $D$-sector, $\rDo\in[0.15,0.50]$~fm$^2$ and $\Do\in[0.02,0.60]$, and the shape ($n=2\ldots6$) are scanned as for the $\phi$. A bound state requires at least the following polarizability $\alpha_{\rm crit}$
\begin{equation}
  \alpha_{\rm crit}=5.1,\;5.9,\;6.6\GeVm
  \qquad\text{at}\qquad
  \langle r^2\rangle_A=0.16,\;0.21,\;0.26~{\rm fm}^2 ,
  \label{eq:omega-floor}
\end{equation}
where $\langle r^2\rangle_A$ is the second moment of the static $\omega$ energy density. At central inputs, for every radius in this range $\alpha_{\rm crit}$ lies below the lower end of the band of Eq.~(\ref{eq:alphanaive}). When all inputs are propagated on a grid
over the full error space, $28\%$ of the configurations give no usable state: $13.7\%$ of the grid violate Eq.~(\ref{eq:admissible}), $3.7\%$ are unbound and $10.8\%$ are bound too deeply for the non-relativistic treatment; where it exists
\begin{equation}
  M=4381\,[4170,4463]~{\rm MeV},\qquad
  \Gamma(J/\psi\,\omega)=1.9\,[0.3,6.0]~{\rm MeV}
  \label{eq:omega-Eb}
\end{equation}
at $68\%$ over the $\omega$ inputs. The error of $x$ is not included: within it, the width can be up to $3.1$ times larger. The mass band is asymmetric because a bound state cannot lie above the $\psi(2S)\omega$ threshold at $4468.8$~MeV. The triplet has an $\eta_c(2S)\omega$ partner, $J^{PC}=1^{+-}$, which would be seen in $\eta_c\,\omega$. It binds in exactly the same configurations and lies about $47$~MeV below the triplet, at $M=4333\,[4123,4415]$~MeV, with a decay width into $\eta_c\,\omega$ of $1.9\,[0.3,6.1]$~MeV at the central $x$; as for the $\phi$ partner, the free $\eta_c(2S)$ width and open charm add to the total. The ground state $J/\psi$ does not bind the $\omega$ anywhere in the error space, since $\alpha(1S)$ of Eq.~(\ref{eq:alpha1S}) lies far below every $\alpha_{\rm crit}$; in particular, the framework does not reach $\chi_{c1}(3872)$~\cite{ParticleDataGroup:2026mpi}. The only established $J/\psi\,\omega$ structure, $\chi_{c0}(3915)$~\cite{ParticleDataGroup:2026mpi}, lies beyond the reach of the framework: as the $\psi(2S)\omega$ state it would be bound by about $550$~MeV  ---  too deeply for the non-relativistic treatment. What the sector predicts is a narrow $0^{++},1^{++},2^{++}$ triplet in the $J/\psi\,\omega$ spectrum between $4.17$ and $4.46$~GeV, for instance in $B\to J/\psi\,\omega\,K$, with its $\eta_c(2S)$ partner in $\eta_c\,\omega$. Its mass would test $\alpha(2S)$, which dominates the band of Eq.~(\ref{eq:omega-Eb}), and the $\omega$ radius together.

\section{The bottom sector: an existence condition for the $\Upsilon(2S)$--$N$
pentaquark}
\label{sec:bottom}

Having fixed the nucleon in Sec.~\ref{sec:pentaquark}, we ask whether it also binds bottomonium: does the $\Upsilon(2S)$--$N$ system, a hidden-bottom pentaquark decaying to $\Upsilon(1S)\,p$, have a bound state? The nucleon inputs are those of Sec.~\ref{sec:pentaquark}, the dispersive densities with their bands, $\nu$ and $\sigma_{\pi N}$, but the coupling in Eq.~(\ref{eq:Heff}) is now taken at the bottomonium scale, $g_b$, as anticipated in Ref.~\cite{Eides:2015dtr} and as in the estimates of Ref.~\cite{Ferretti:2018ojb}, so that the potential carries $g_s^2/g_b^2=(g_s^2/g_c^2)(g_c^2/g_b^2)$. Potential models~\cite{Deng:2016stx,Deng:2016ktl,Barnes:2005pb,Eichten:2007qx} and the leading-order coupling~\cite{Gluck:1998xa} give $g_c^2/g_b^2=1.38$--$1.56$; we take $1.5\pm0.2$. The one quantity the charm sector does not fix is the bottomonium polarizability $\aY$: a mass therefore cannot be predicted, but the value of $\aY$ above which the state exists can, with nothing tuned or fitted.
With $m_{\Upsilon(1S)}=9460.3$ and $m_{\Upsilon(2S)}=10023.3$~MeV~\cite{ParticleDataGroup:2026mpi} the thresholds are $10398.6$ and $10961.5$~MeV, and $\mu_2=858$~MeV.

\subsection{The critical polarizability and its ratio to $\alpha(2S)$}
\label{sec:bottom-crit}

Solving the radial problem of Eq.~(\ref{eq:schrod}) for the $\Upsilon(2S)$--$N$ system with the dispersive nucleon, and propagating all nucleon and model uncertainties, we find that a bound state first appears at
\begin{empheq}[box=\fbox]{equation}
  \aY^{\rm crit} = 6.5\,^{+2.6}_{-2.2}\GeVm .
  \label{eq:bottom-crit}
\end{empheq}
It is the bottom-sector analogue of $\alpha_{\rm crit}(1S)$ in Sec.~\ref{sec:scattlen} and of the $\omega$ condition, Eq.~(\ref{eq:omega-floor}). The error is dominated by $g_s^2/g_c^2$, $\pm1.8\GeVm$; the $A_N$ and $\mathcal D_N$ bands and $g_c^2/g_b^2$ give about $\pm0.9$ each, $\nu$ about $\pm0.6$, and the scalar form factor nothing. The coupling ratio $g_s^2/g_c^2$ alone contributes $27\%$, as for every polarizability of Sec.~\ref{sec:pentaquark}, but it cancels exactly in the ratio of two polarizabilities computed from the same inputs; of the couplings, only $g_c^2/g_b^2$ remains in it. To remove $g_s^2/g_c^2$, we extract the charmonium $\alpha(2S)$ from the same inputs and form the ratio
\begin{equation}
\frac{\aY^{\rm crit}}{\alpha(2S)} \;=\; 0.581\,^{+0.134}_{-0.125} ,
  \label{eq:bottom-ratio}
\end{equation}
so that Eq.~(\ref{eq:bottom-crit}) can be restated as
\begin{equation}
  \text{the }\Upsilon(2S)N\text{ pentaquark exists}
  \iff \aY > 0.58\,\alpha(2S) .
  \label{eq:bottom-ratiostate}
\end{equation}

\subsection{Confronting the estimate, and what would settle it}
\label{sec:bottom-estimate}

If $\aY$ were known, the framework would give the mass of the hidden-bottom pentaquark, or at least decide whether it exists, but $\aY$ has not been determined; the only handle is the leading-order multipole estimate. The Coulombic formula of Ref.~\cite{Eides:2015dtr} gives $\alpha(nS)\propto n^2c_na_0^3/g^2$; with $a_0=2/(m_QC_F\alpha_s)$ and the Coulomb splitting $\Delta E=\tfrac{3}{16}m_Q(C_F\alpha_s)^2$, fixing $\alpha_s$ from the measured $2S$--$1S$ splitting gives $\alpha(2S)\propto1/(m_Q\,\Delta E^2)$, so 
\begin{equation}
  \frac{\aY}{\alpha(2S)}
  \;=\;\frac{m_c}{m_b}\left(\frac{\Delta E_{c\bar c}}{\Delta E_{b\bar b}}\right)^{\!2}
  \;\simeq\;0.33\text{--}0.44 ,
  \label{eq:bottom-pert}
\end{equation}
with $\Delta E_{c\bar c}=589$ and $\Delta E_{b\bar b}=563$~MeV~\cite{ParticleDataGroup:2026mpi}; the range reflects the scheme dependence of the heavy-quark masses, $m_c/m_b=0.30$--$0.40$~\cite{ParticleDataGroup:2026mpi}. With $\alpha(2S)$ of Eq.~(\ref{eq:alphanaive}) this gives $\aY\simeq 3.6$--$4.8\GeVm$.

The leading-order formula is, however, unreliable. With the Bohr radius fixed from the splitting it gives $\alpha(1S)\simeq0.2\GeVm$ for charmonium, ten times below Eq.~(\ref{eq:alpha1S}); with a perturbative Bohr radius Ref.~\cite{Ferretti:2018ojb} obtains $\aY=23$--$33\GeVm$, but also $\simeq300\GeVm$ for the charmonium $\alpha(2S)$, twenty-seven times Eq.~(\ref{eq:alphanaive}). Only the ratio of Eq.~(\ref{eq:bottom-pert}), which involves neither the coupling nor the Bohr radius, is usable, and it places $\aY$ below $\aY^{\rm crit}$: at the estimate the state would not be bound.

\begin{figure}[t]
  \includegraphics[width=\columnwidth]{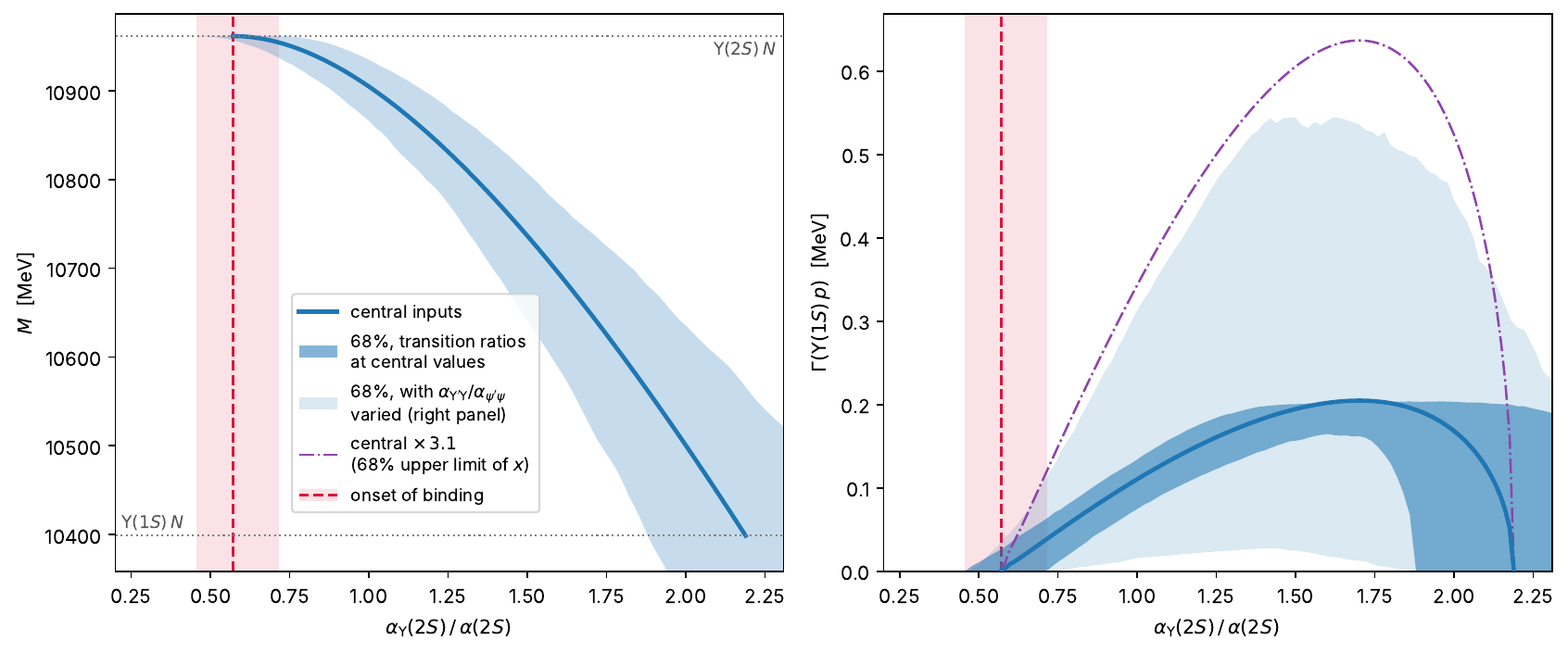}
\caption{Mass (left) and width (right) of the $\Upsilon(2S)$--$N$ state against $\aY/\alpha(2S)$. Solid: central inputs. Dark band: $68\%$ of the nucleon and coupling inputs, with the transition ratios $\alpha_{\Upsilon'\Upsilon}/\alpha_{\psi'\psi}$ and $\alpha_{\rm tr}/\alpha(2S)$ of Eq.~(\ref{eq:bottom-width}) at their central values; light band (right): $\alpha_{\Upsilon'\Upsilon}/\alpha_{\psi'\psi}$ also varied, at the central $\alpha_{\rm tr}/\alpha(2S)$. Purple dash-dotted (right): the central curve times $3.1$, the $68\%$ upper limit of $x$. Red dashed vertical: onset of binding, Eq.~(\ref{eq:bottom-ratio}), with its $68\%$ band shaded. Dotted (left): the $\Upsilon(1S)N$ and $\Upsilon(2S)N$ thresholds.}
  \label{fig:bottom-relation}
\end{figure}

As functions of $\aY/\alpha(2S)$, in which $g_s^2/g_c^2$ cancels (but not $g_c^2/g_b^2$), mass and width each follows a single curve (Fig.~\ref{fig:bottom-relation}), from the onset of binding to the $\Upsilon(1S)N$ threshold at $\aY/\alpha(2S)=2.20\,^{+0.43}_{-0.32}$. Once the mass of such a pentaquark is measured, the figure gives the bottomonium polarizability: an $\Upsilon(1S)\,p$ peak at $10600$~MeV, for example, would mean $\aY=(1.83\,^{+0.28}_{-0.25})\,\alpha(2S)$, i.e.\ $\aY=20\,^{+14}_{-9}\GeVm$ with $\alpha(2S)$ of Eq.~(\ref{eq:alphanaive}). For the width, the transition strength is also written through ratios,
\begin{equation}
  \frac{\alpha_{\rm tr}^{\Upsilon}}{\aY}
  =\frac{\alpha_{\Upsilon'\Upsilon}}{\alpha_{\psi'\psi}}\,
   \frac{g_c^2}{g_b^2}\,
   \frac{\alpha_{\rm tr}}{\alpha(2S)}\,\frac{\alpha(2S)}{\aY},
  \label{eq:bottom-width}
\end{equation}
with $|\alpha_{\Upsilon'\Upsilon}|=0.29\pm0.20\GeVm$~\cite{Chen:2019gty} and $|\alpha_{\psi'\psi}|=1.44\pm0.02\GeVm$~\cite{Chen:2019hmz} from the $\pi\pi$ transitions, and $\alpha_{\rm tr}/\alpha(2S)$ from Eq.~(\ref{eq:atrN}). The state is narrow: $\Gamma\le0.2$~MeV on the central curve and below $0.55$~MeV within the $68\%$ band of the other errors, most of which comes from $\alpha_{\Upsilon'\Upsilon}/\alpha_{\psi'\psi}$ (Fig.~\ref{fig:bottom-relation}); within the error of Eq.~(\ref{eq:atrN}) all widths can be up to $3.1$ times larger.

We do not pursue the meson analogues $\Upsilon(2S)$--$\phi$ and $\Upsilon(2S)$--$\omega$, where unknown light-meson densities add to the unknown $\aY$. What the framework predicts is the condition: the absence of the state would bound $\aY<0.58\,\alpha(2S)$, and an observed state would give $\aY$ through its mass and test the framework through its width.

\section{Summary and outlook}
\label{sec:summary}

This work recalibrates the hadrocharmonium framework of Refs.~\cite{Eides:2015dtr,Perevalova:2016dln,Eides:2017xnt,Eides:2019tgv,Panteleeva:2018ijz}, which rested on model densities of the light hadron and carried no error budget. The nucleon densities now come from a dispersive analysis, the quark-mass term of the trace anomaly is restored, and every number is quoted with a propagated uncertainty; Table~\ref{tab:results} collects the results.

\begin{table}[tb]
\caption{Results of this work. The first block is fitted to data: $\alpha(2S)$ to the $P_c$ centroid, $\alpha_{\rm tr}/\alpha$ and the open-charm normalization to the two $P_c$ widths. These are carried unchanged to every other sector, which adds only its own input: the lattice scattering length for $\alpha(1S)$, the $\phi$ and $\omega$ densities, and $g_c^2/g_b^2$ for the bottom sector. Uncertainties are $68\%$ intervals over the varied inputs.} 
\label{tab:results}
\begin{ruledtabular}
\begin{tabular}{llll}
quantity & value & comment & Eq. \\
\hline
$\alpha(2S)$ & $10.9\,^{+5.9}_{-4.1}\GeVm$ & $P_c$ centroid, dispersive nucleon & (\ref{eq:alphanaive})\\
$\alpha_{\rm tr}/\alpha$ & $0.048\,^{+0.037}_{-0.048}$ & two $P_c$ widths & (\ref{eq:atrN})\\
$\alpha_{\rm tr}/\alpha$ & $\le0.065\,^{+0.026}_{-0.016}$ & $P_c(4457)$ width, model independent & (\ref{eq:atrbound})\\
$\mathcal{B}(P_c(4440)\to J/\psi\,p)$ & $0.17\,^{+0.37}_{-0.17}$ &two $P_c$ widths & (\ref{eq:BPc})\\
$\mathcal{B}(P_c(4457)\to J/\psi\,p)$ & $0.56\,^{+0.44}_{-0.56}$ & two $P_c$ widths & (\ref{eq:BPc})\\
\hline
$\alpha(1S)$ & $2.3\,^{+0.7}_{-0.7}\GeVm$ & lattice $J/\psi N$ scattering length & (\ref{eq:alpha1S})\\
$\alpha(2S)/\alpha(1S)$ & $5.0\,^{+1.7}_{-1.3}$ & ratio, $g_s^2/g_c^2$ cancels & (\ref{eq:ratio21})\\
$\alpha_{\rm crit}(1S)$ & $5.2\pm1.7\GeVm$ & $J/\psi N$ does not bind & (\ref{eq:acrit1S})\\
\hline
$M(\eta_c(2S)N)$ & $4404\pm3$~MeV & spin independence of $\alpha$ & (\ref{eq:etac2SN})\\
$\Gamma(\eta_c(2S)N)$ & $15$--$32$~MeV & without / with open charm as for $P_c(4440)$; includes $\Gamma(\eta_c(2S))$ & (\ref{eq:etac2Sobs})\\
\hline
$\Gamma(J/\psi\,\phi;4294)$ & $6.6\,^{+1.0}_{-0.9}$~MeV & $\alpha$ carried to the $\phi$; $C_\phi=2.83$~GeV, value at central $x$ & (\ref{eq:Gamma4294})\\
$\mathcal{B}(\chi_{c1}(4274)\to J/\psi\,\phi)$ & $0.71\,\mathcal B(P_c(4440)\to J/\psi\,p)$ &independent of $x$, at central totals; $\simeq12\%$ at central $x$ & (\ref{eq:Bratio})\\
$\alpha_{\rm tr}/\alpha$ & $\le0.137\,^{+0.017}_{-0.014}$ & $\chi_{c1}(4274)$ width, $\mathcal B_\phi\le1$ & Sec.~\ref{sec:states}\\
$\rA$ of the $\phi$ & $<0.32\;{\rm fm}^2$ & bound on the $\phi$, for $\alpha\le16.8\GeVm$ & (\ref{eq:rAbound})\\
$M(\psi(2S)\omega)$ & $4381\,[4170,4463]$~MeV & triplet centroid, $\alpha$ carried to the $\omega$ & (\ref{eq:omega-Eb})\\
$M(\eta_c(2S)\phi)$ & $\simeq4247$~MeV &$1^{+-}$, in $\eta_c\,\phi$; for the triplet centroid at $4294$~MeV & Sec.~\ref{sec:states}\\
$M(\eta_c(2S)\omega)$ & $4333\,[4123,4415]$~MeV &$1^{+-}$, in $\eta_c\,\omega$ &Sec.~\ref{sec:omega}\\
\hline
$\alpha_{\rm crit}(\omega)$ & $5.1$--$6.6\GeVm$ & $\rAo=0.16$--$0.26\;{\rm fm}^2$ & (\ref{eq:omega-floor})\\
$\aY^{\rm crit}$ & $6.5\,^{+2.6}_{-2.2}\GeVm$ & $\Upsilon(2S)N$ binds & (\ref{eq:bottom-crit})\\
$\aY^{\rm crit}/\alpha(2S)$ & $0.581\,^{+0.134}_{-0.125}$ & ratio, $g_c^2/g_b^2$ remains & (\ref{eq:bottom-ratio})\\
\end{tabular}
\end{ruledtabular}
\end{table}
Two quarkonium numbers are fitted, both to the $\psi(2S)$--$N$ pentaquark: $\alpha(2S)$ to the $P_c$ centroid, and $\alpha_{\rm tr}/\alpha$, with the open-charm normalization, to the two $P_c$ widths. Both are carried unchanged to every other sector, which adds only its own input. The bound states come in multiplets split only by the $\mathcal{O}(1/m_Q)$ hyperfine interaction, and since $\alpha$ does not depend on the heavy-quark spin, each $\psi(2S)$ level has an $\eta_c(2S)$ partner about $47$~MeV below it. In this picture $P_c(4440)$ and $P_c(4457)$ form the $\psi(2S)N$ doublet, and $\chi_{c1}(4274)$ is the $1^{++}$ member of the $\psi(2S)\phi$ triplet, the structure with the largest $J/\psi\,\phi$ fraction under every variation of the inputs. $P_c(4312)$ cannot be $\psi(2S)N$ at the same $\alpha$; it could be the $\chi_{c0}N$ state proposed in Ref.~\cite{Eides:2019tgv}, as could $P_c(4337)$, but only one of them. Not yet seen are the $\eta_c(2S)N$ state at $4404\pm3$~MeV, decaying to $\eta_c\,p$; the $0^{++}$ and $2^{++}$ partners of $\chi_{c1}(4274)$, within tens of MeV of it and obeying the interval rule; a $\psi(2S)\omega$ triplet at $4381\,[4170,4463]$~MeV; and the $\eta_c(2S)$ partners of both triplets, in $\eta_c\,\phi$ and $\eta_c\,\omega$. For the $\Upsilon(2S)N$ pentaquark the framework gives not the state but the condition for its existence, $\aY>0.58\,\alpha(2S)$, which the leading-order estimate does not reach.

Absolute polarizabilities are not the robust output. Every extraction of $\alpha$ is degenerate with the densities of the target it is fitted through --- a more compact target needs a smaller $\alpha$ for the same $P_c$ mass --- which is why the literature values range without disagreeing about the mechanism. Ratios remove the coupling ratio $g_s^2/g_c^2$ exactly (the bottom-to-charm ratio keeps $g_c^2/g_b^2$), and reduce the density dependence when both polarizabilities come from the same densities. They do not remove it: $\alpha(2S)/\alpha(1S)$ is $14.8$ through the lattice potential and $5.0$ here. The transition strength is constrained from both sectors, $\alpha_{\rm tr}/\alpha=0.048\,^{+0.037}_{-0.048}$ ($\le0.065$) from the $P_c$ widths and $\le0.137$ from $\chi_{c1}(4274)$, with different light hadrons, thresholds and experiments. The $\phi$ bound is satisfied, and the two sectors together fix the ratio of the two branching fractions, Eq.~(\ref{eq:Bratio}), independent of $x$. The $J/\psi\,h$ widths of all sectors scale with the common $x$, which the doublet determines only weakly; a measured branching fraction would fix it.

What would sharpen the picture, in order of leverage: a determination of $g_s^2/g_c^2$, the largest model uncertainty in every absolute polarizability obtained here, and of $g_c^2/g_b^2$, which with $\aY/\alpha(2S)$ decides the bottom sector;  a total EMT and sigma term of the $\phi$, which would turn that sector into a second determination of $\alpha$; and, experimentally, the $J^P$ of $P_c(4312)$ and of the doublet, a search for the $\eta_c(2S)N$ state in $\Lambda_b\to\eta_c\,p\,K$, the partners of $\chi_{c1}(4274)$, and any absolute $J/\psi$ branching fraction: of the $P_c$, predicted at $0.17$ and $0.56$, or of $\chi_{c1}(4274)$, predicted at $0.71$ times that of $P_c(4440)$.

Much of the apparatus used here: the identification of the binding potential with the EMT densities, the spin-one GFF decomposition, the mechanical language of pressure and von Laue stability, was driven by Maxim Polyakov.~The agenda he set, one $\alpha$ across sectors, the bottom analogues, light hadrons other than the nucleon, has been dormant since 2021. This paper leaves the framework in a state in which it can be further picked up: the formalism is assembled once, for a light hadron of arbitrary spin, and each sector is an application of it with its inputs classified and its limitations stated.

\begin{acknowledgments}
We are grateful to Xiong-Hui Cao for sharing the nucleon GFF data from the dispersive analysis.~We would also like to thank Michael Eides and Jambul Gegelia for valuable comments on the manuscript.
\end{acknowledgments}

\appendix
\section{Open-charm amplitudes}
\label{app:opencharm}

This appendix computes the open-charm widths $\hat\Gamma^{(J)}_{\rm open}$ of the two members of the doublet. Only their ratio $r=\hat\Gamma^{(1/2)}_{\rm open}/\hat\Gamma^{(3/2)}_{\rm open}$ enters the fit, through Eq.~(\ref{eq:xsol}). The mechanism, vertices and couplings are those of Ref.~\cite{Eides:2018lqg}. We differ in the wave function, which is that of Sec.~\ref{sec:alphacalc}, in evaluating the amplitudes in momentum space rather than in coordinate space, and in the cutoff, a covariant dipole in the four-momentum of the exchanged $D$, Eq.~(\ref{eq:FF}), instead of the static dipole of Refs.~\cite{Eides:2017xnt,Eides:2018lqg}. The $\Sigma_c^*\bar D$ amplitude, for which Ref.~\cite{Eides:2018lqg} gives only the result, is written out here, and the corrections needed in the coordinate-space expressions of Ref.~\cite{Eides:2018lqg} are listed at the end.

The decays of a $\psi(2S)N$ bound state into $B_c\bar D^{(*)}$, with $B_c=\Lambda_c,\Sigma_c,\Sigma_c^*$, proceed through the exchange of a $D$ meson. The $\psi(2S)$ turns into $\bar D^{(*)}$ and a virtual $D$, which the nucleon absorbs, $DN\to B_c$~\cite{Eides:2018lqg}. With $\bm k$ the final c.m.\ momentum and $\widetilde\Psi$ the momentum-space wave function of Eq.~(\ref{eq:Gexact}), the amplitude is
\begin{equation}
  \mathcal A=\int\!\frac{d^3q}{(2\pi)^3}\,\widetilde\Psi(\bm q)\,
  \frac{\mathcal N(\bm q,\bm k)\,F(\bm Q^2)}{M_*^2+\bm Q^2},
  \qquad \bm Q=\bm q-\bm k .
  \label{eq:Aopen}
\end{equation}
Here $\mathcal N$ is the product of the two vertices of Ref.~\cite{Eides:2018lqg}, reduced non-relativistically for the baryons and kept with full four-vector kinematics for the $\bar D^*$. The exchanged $D$ carries the four-momentum $q_D=(E_{B_c}-M_N,\bm Q)$, so that $M_D^2-q_D^2=M_*^2+\bm Q^2$ with $M_*^2=M_D^2-(E_{B_c}-M_N)^2$. The form factor of Eq.~(\ref{eq:FF}) then reads $F=\big[(\Lambda_*^2-M_*^2)/(\Lambda_*^2+\bm Q^2)\big]^2$ with $\Lambda_*^2=\Lambda^2-(E_{B_c}-M_N)^2$, the dipole of Ref.~\cite{Eides:2017xnt} with $\Lambda\to\Lambda_*$. Although $\Lambda$ is the same in all channels, $\Lambda_*$ is not: the
subtraction $(E_{B_c}-M_N)^2$ differs from channel to channel. That same subtraction drops out of the difference, so the numerator, $\Lambda_*^2-M_*^2=\Lambda^2-M_D^2$, is channel-independent and cancels in $r$. The smeared contact term that $F$ generates from $Q_iQ_j/(M_*^2+\bm Q^2)$ is removed, $Q_iQ_j\to Q_iQ_j-\tfrac13\delta_{ij}(M_*^2+\bm Q^2)$, as in Ref.~\cite{Eides:2017xnt}.

The width of member $J$ requires $|\mathcal A|^2$ averaged over its states and summed over the final spins $f$,
\begin{equation}
  \langle|\mathcal A|^2\rangle_J=\frac{1}{2J+1}\sum_{M,f}\int\!\frac{d\Omega_k}{4\pi}\,\big|\langle f|\mathcal A|JM\rangle\big|^2,
  \qquad
  |JM\rangle=\sum_{m,m'}\langle1m,\tfrac12m'|JM\rangle\,\bm\varepsilon_m\chi_{m'} ,
  \label{eq:Jproj}
\end{equation}
which we evaluate numerically for $\Lambda_c\bar D^*$ and $\Sigma_c^*\bar D$. For $\Lambda_c\bar D$ and $\Sigma_c\bar D$ it can be done in closed form. The baryon vertex reduces to $\bm\sigma\cdot(\bm Q+a_1\bm k)$, with $a_1=1-2M_N/(E_{B_c}+M_{B_c})$, and the $\psi(2S)DD$ vertex to $\bm\varepsilon\cdot(\bm Q+a_2\bm k)$, with $a_2=-1$. After the $\bm q$ integration only the direction $\hat{\bm k}$ is left, and the amplitude has one $S$-wave and one $D$-wave structure,
\begin{equation}
  \mathcal A=\mathcal A_S\,\bm\sigma\cdot\bm\varepsilon
  +\mathcal A_D\Big[(\bm\sigma\cdot\hat{\bm k})(\hat{\bm k}\cdot\bm\varepsilon)-\tfrac13\,\bm\sigma\cdot\bm\varepsilon\Big],
  \label{eq:PS}
\end{equation}
with $\mathcal A_S$ and $\mathcal A_D$ scalar functions of $|\bm k|$. Equation~(\ref{eq:Jproj}) then gives $\langle|\mathcal A|^2\rangle_{1/2}=3\,|\mathcal A_S|^2$ and $\langle|\mathcal A|^2\rangle_{3/2}=\tfrac13\,|\mathcal A_D|^2$: $J=\tfrac12$ decays only in the $S$ wave and $J=\tfrac32$ only in the $D$ wave. $\mathcal A_D$ is a near cancellation among the terms of $\mathcal N$, so the $J=\tfrac32$ widths of these two channels are negligible and not reliably calculable.

The open-charm width of member $J$ is the sum over the four channels,
\begin{equation}
  \hat\Gamma^{(J)}_{\rm open}=\sum_{c}\Phi_c(k_{c,J})\,\big\langle|\mathcal A_c|^2\big\rangle_J,
  \qquad c=\Lambda_c\bar D,\ \Sigma_c\bar D,\ \Lambda_c\bar D^*,\ \Sigma_c^*\bar D,
  \label{eq:Gopenhat}
\end{equation}
where $k_{c,J}$ is the decay momentum of channel $c$ at the mass $M_J$, and the prefactor $\Phi_c$ contains the phase space, the spinor normalization and the couplings; for $\Lambda_c\bar D$ and $\Sigma_c\bar D$ it is that of Eq.~(48) of Ref.~\cite{Eides:2018lqg}. A common rescaling of the couplings cancels in $r$.

The other two channels, which carry most of the open charm, differ from Ref.~\cite{Eides:2018lqg} in one point each. For $\Lambda_c\bar D^*$, Ref.~\cite{Eides:2018lqg} uses its Eq.~(52), which moves momentum factors of the $\psi(2S)DD^*$ vertex into $\Phi_c$; we keep this vertex with full four-vector kinematics in $\mathcal N$, so $\Phi_c$ is that of Eq.~(48) with $g_{\psi'DD^*}$. For $\Sigma_c^*\bar D$, for which Ref.~\cite{Eides:2018lqg} gives no expression, the gradient vertex has no $\gamma^5$: the baryon-side momentum then comes from $\partial_\mu D^\dagger$, which gives $a_1=(E_{\Sigma_c^*}-M_N)/E_{\Sigma_c^*}$ in $\mathcal N$, and the spinor factor in $\Phi_c$ is $(M_{\Sigma_c^*}+E_{\Sigma_c^*})\,2M_N$ instead of the $(M+E)/2M_N$ of Eq.~(48). The final $\Sigma_c^*$ spin states $f$ in Eq.~(\ref{eq:Jproj}) are $\sum\langle1\lambda,\tfrac12s|\tfrac32S\rangle\,\bm\varepsilon_\lambda\chi_s$.

The coordinate-space expressions of Ref.~\cite{Eides:2018lqg}, its Eq.~(34) with the partial-wave expansion, give the amplitudes of Eq.~(\ref{eq:Aopen}) after the following corrections:
(i)~Eq.~(47) of Ref.~\cite{Eides:2018lqg} omits the phases $(-i)^L$ of the partial-wave expansion. With them, the derivative term adds coherently and the central--tensor cross term changes sign.
(ii)~The sign of the derivative term, which the incoherent expression cannot determine, is fixed by Eq.~(\ref{eq:Aopen}). With the coherent sum it makes the $J=\tfrac32$ $\Lambda_c\bar D$ width negligible instead of $0.6$~MeV.
(iii)~In Eq.~(50), $M_t(0,\tfrac32|0)\to M_t(0,\tfrac32|2)$, since the tensor operator is pure $L=2$, and $2b(1+3b)k^4/M_*^4\to2bk^2/M_*^2+6b^2k^4/M_*^4$.
(iv)~In Eq.~(51) the denominator of $a_2$ is $M_{\Lambda_c}+E_{\Lambda_c}$, as in Eq.~(46).
(v)~No point-like contact term is added to the regularized potentials, which already subtract the smeared one.
The coefficient $b=-a_1a_2$ of Eq.~(34) and the coefficients of Eq.~(46) are correct as published. The overall normalization of the open-charm widths does not enter our results in any case: only the ratio $r$ is used, and the scale $s$ is fitted.

\section{Multipole decomposition of the light-hadron EMT}
\label{app:multipole}

The energy density and the stress tensor of a hadron of spin $S_h$ decompose into multipoles of its spin operator of even rank $\ell\le2S_h$: odd ranks are forbidden by parity and time reversal, and a symmetric traceless rank-$\ell$ tensor built from the spin matrices vanishes for $\ell>2S_h$. The decomposition is fixed by the angular and spin algebra and is therefore common to all prescriptions for the densities. The quadrupole structures are built from
\begin{equation}
  Y_2^{ij}=n^in^j-\tfrac13\delta^{ij},
  \qquad
  \hat Q^{ik}=\tfrac12\big(\hat S^i\hat S^k+\hat S^k\hat S^i\big)-\tfrac13S_h(S_h+1)\,\delta^{ik},
  \qquad
  \hat Q^{ij}Y_2^{ij}=(\hat{\bm S}_h\!\cdot\!\bm n)^2-\tfrac13S_h(S_h+1).
  \label{eq:Q2}
\end{equation}
We follow the parametrization of the EMT of Ref.~\cite{Panteleeva:2020ejw}, in which every multipole pressure and shear force derives from a generalized $D$-form factor,
\begin{equation}
  p_n(r)=\frac{1}{6m_h}\nabla^2\widetilde{\mathcal{D}}_n(r),
  \qquad
  s_n(r)=-\frac{1}{4m_h}\,r\frac{d}{dr}\frac1r\frac{d}{dr}\widetilde{\mathcal{D}}_n(r),
  \qquad n=0,2,3,
  \label{eq:pnsn}
\end{equation}
where $\widetilde F(r)\equiv\int\!\frac{d^3q}{(2\pi)^3}\,e^{-i\bm q\cdot\bm r}F(-\bm q^2)$ here and below. Equation~(\ref{eq:dens}) is the case $n=0$, and $\int d^3r\,p_n=0$ for every $n$.

We use the static definition of the densities of Ref.~\cite{Panteleeva:2023evj}, whose form-factor combinations are given in Eq.~(C2) there and are connected with the generalized $D$-form factors by
\begin{equation}
  \widetilde{\mathcal D}_0=-4\,\widetilde{\mathcal D}_0^{\rm BF},
  \qquad
  \widetilde{\mathcal D}_2=2\,\widetilde{\mathcal D}_2^{\rm BF}
   -\frac{4}{m_h^2}\,r^2\frac{d}{dr}\frac{1}{r^2}\frac{d}{dr}\widetilde{\mathcal D}_3^{\rm BF},
  \qquad
  \widetilde{\mathcal D}_3=\frac{8}{m_h^2}\,r^3\frac{d}{dr}\frac{1}{r^3}\frac{d}{dr}\widetilde{\mathcal D}_3^{\rm BF},
  \label{eq:Dnr}
\end{equation}
\begin{equation}
  \varepsilon_0(r)=m_h\,\widetilde{\mathcal E}_0^{\rm BF}(r),
  \qquad
  \varepsilon_2(r)=-\frac{1}{m_h}\,r\frac{d}{dr}\frac1r\frac{d}{dr}\widetilde{\mathcal E}_2^{\rm BF}(r).
  \label{eq:eps02}
\end{equation}

For $S_h=1$ the expansion stops at the quadrupole, and a rotationally invariant density can contain only the structures $\delta_{\sigma'\sigma}$ and $\hat Q^{ij}Y_2^{ij}=(\hat{\bm S}_h\!\cdot\!\bm n)^2-\tfrac23$. Both $\hat Q^{ij}$ and $Y_2^{ij}$ are traceless, so of the quadrupole structures of the stress tensor only two survive in its trace,
\begin{equation}
  T^{ii}(\bm r)=3p_0(r)+\big[3p_3(r)-2s_2(r)\big]\,\hat Q^{ij}Y_2^{ij},
  \label{eq:trace}
\end{equation}
and with $\sigma_h=\sigma_h^{(0)}+\sigma_h^{(2)}\hat Q^{ij}Y_2^{ij}$, where $\sigma_h^{(2)}$ is given by the second form factor of the scalar current of a spin-one hadron, the potential of Eq.~(\ref{eq:Vtot}) takes the form of Eq.~(\ref{eq:Vmultipole}) with
\begin{align}
  V_0(r)&=-\alpha\frac{4\pi^2}{b}\frac{g_c^2}{g_s^2}
   \Big[\nu\varepsilon_0-3p_0-\sigma_h^{(0)}\Big],\nonumber\\
  V_2(r)&=-\alpha\frac{4\pi^2}{b}\frac{g_c^2}{g_s^2}
   \Big[\nu\varepsilon_2-3p_3+2s_2-\sigma_h^{(2)}\Big],
  \label{eq:V2}
\end{align}
and $\int d^3r\,\sigma_h^{(0)}=\sigma_h$. Only $V_0$ enters the numbers of this work: $\varepsilon_2$, $p_3$, $s_2$ and $\sigma_h^{(2)}$ are unknown for the $\phi$ and the $\omega$ and are set to zero (Sec.~\ref{sec:spinhalf}).

Equation~(\ref{eq:Vmultipole}) contains a tensor force: $\hat T_2$ does not commute with $\bm L$, and in the $j\equiv|\bm L+\bm S_h|=1$ sector of the $S$-wave ground state it mixes $L=0$ and $L=2$, so the Hamiltonian is
\begin{equation}
 H=\begin{pmatrix}
  -\dfrac{\nabla_0^2}{2\mu_2}+V_0 & \dfrac{\sqrt{2}}{3}V_2\\[8pt]
  \dfrac{\sqrt{2}}{3}V_2 & -\dfrac{\nabla_2^2}{2\mu_2}+\dfrac{3}{\mu_2 r^2}+V_0-\dfrac13 V_2
 \end{pmatrix}.
 \label{eq:coupled}
\end{equation}
The operator is the deuteron tensor force in disguise: for two spin-$\tfrac12$ particles coupled to $S=1$, $S_{12}=3(\bm\sigma_1\!\cdot\!\bm n)(\bm\sigma_2\!\cdot\!\bm n)-\bm\sigma_1\!\cdot\!\bm\sigma_2=6\,\hat T_2$, so the angular matrix elements in the $|L,S_h\!=\!1;j\!=\!1\rangle$ basis are the standard $^3S_1$--$^3D_1$ ones, $0$, $2\sqrt{2}$ and $-2$, divided by six: $\langle L{=}0|\hat T_2|L{=}0\rangle=0$, $\langle L{=}0|\hat T_2|L{=}2\rangle=\sqrt{2}/3$ and $\langle L{=}2|\hat T_2|L{=}2\rangle=-1/3$.

The vanishing diagonal $S$-wave element is property (b) of Sec.~\ref{sec:theorem}, so the leading effect of $V_2$ is the second-order shift
\begin{equation}
  \delta E \;\sim\; -\,\frac{2}{9}\,
  \frac{\big|\langle D|V_2|S\rangle\big|^2}{\Delta E_{SD}},
  \label{eq:V2secondorder}
\end{equation}
with the $S$--$D$ gap dominated by the centrifugal barrier, $\Delta E_{SD}\simeq3/(\mu_2r^2)\simeq1.3$~GeV at the rms radius of the $\psi(2S)\phi$ solutions, $r\simeq0.34$~fm; by Sec.~\ref{sec:theorem} it is common to $J=0,1,2$.

\section{Numerical method}
\label{app:num}

\paragraph*{Bound states.} The radial equation, Eq.~(\ref{eq:schrod}), is solved on the uniform grid $r_i=ih$, $i=1,\dots,N$, with step $h=r_{\max}/(N+1)$ and $u(0)=u(r_{\max})=0$. The three-point formula for $u''$ turns it into a symmetric tridiagonal eigenvalue problem with diagonal $1/(\mu_2h^2)+V(r_i)$ and off-diagonal $-1/(2\mu_2h^2)$. We use $r_{\max}=30$--$32$~GeV$^{-1}$ with $N=4000$--$7000$, and $r_{\max}=80$~GeV$^{-1}$ with $N=16000$ for $\Upsilon(2S)N$, whose states near threshold extend far out. Doubling $r_{\max}$ or $N$ changes no energy quoted in the text by more than $0.01$~MeV, so the numerical error is negligible against the physical uncertainties.

\paragraph*{Scattering length and critical polarizabilities.} The $J/\psi N$ scattering length and the critical polarizabilities $\alpha_{\rm crit}(1S)$, $\alpha_{\rm crit}(\omega)$ and $\aY^{\rm crit}$ are zero-energy quantities, which the eigenvalue problem cannot resolve: with $u(r_{\max})=0$, a state bound by less than about $1$~MeV comes out unbound. They are obtained from the solution of Eq.~(\ref{eq:schrod}) at $E_{\rm bind}=0$, integrated outward from $u(0)=0$ with the Numerov method. Beyond the range of $V$ it is the line $u=C(r-a)$, whose intercept is the scattering length; its nodes count the bound states, and the critical polarizabilities follow by bisection on this count.

\paragraph*{Parameter sweeps.} The $\phi$ inputs that have no source, the three radii and $\Dphi$ of Eq.~(\ref{eq:box}), are sampled on Sobol sequences~\cite{Sobol:1967}, which cover the box more evenly than random points. With the mass left free (Sec.~\ref{sec:locus}), the box is swept at the central $\alpha$ and at the two edges of its envelope, and at the two edges of the $\nu_\phi$ range, all at the central $\sigs$. Points whose densities violate Eq.~(\ref{eq:admissible}) are discarded; since the condition involves only the densities and $\nu_\phi$, never $\alpha$, one admissible set serves the whole envelope. With the mass imposed, Eq.~(\ref{eq:Gamma4294}), the remaining inputs, $\sigs$ and $\alpha$ included, are sampled in the same way, and $\rA$ is solved for at each point; solving for $\Dphi$ instead leaves the width within its band. The shape systematic compares each $n$-pole with the tripole at the same radii. The $\omega$ inputs of Sec.~\ref{sec:omega} are evaluated on a regular grid instead, each at the ends of its error or range, $\alpha$, $\rAo$ and $\Do$ also at the center, and the shape over the same $n$-poles as for the $\phi$.

\section{Nucleon input: extrapolation, error model and $G_S$}
\label{app:inputs}

\emph{Extrapolation.} The densities of Eq.~(\ref{eq:dens}) are Fourier transforms over all spacelike $t$, while the form factors $F=A_N,J_N,\mathcal{D}_N,G_S$ are tabulated only up to $Q^2_{\max}=2.1\;{\rm GeV}^2$ ($1.0\;{\rm GeV}^2$ for $G_S$). What lies beyond determines most of the densities near the origin, where the $\psi(2S)$ sits, so it has to be continued. Inside the tabulated range we interpolate with a cubic spline; beyond it we attach
\begin{equation}
  F(t)=\sum_{k=n,\,n+1}\frac{C_k}{(1-t/\Lambda^{2})^{k}},
  \qquad -t>Q^2_{\max},
  \label{eq:tail}
\end{equation}
with $\Lambda$ from a least-squares fit of $|F|^{-1/n}$, linear in $Q^2$, to the tabulated points, and $C_n,C_{n+1}$ fixed by matching $F$ and $F'$ at $Q^2_{\max}$. We take $n=3$ for all  form factors; when the bands are sampled (Sec.~\ref{sec:alphacalc}), $n$ stays fixed and $\Lambda$, $C_n$ and $C_{n+1}$ are refitted to each sampled curve. 

The transform then needs no cutoff. Each form factor is split into Eq.~(\ref{eq:tail}), now used at all $t$ and transformed in closed form, plus the difference between the data and Eq.~(\ref{eq:tail}); that difference vanishes above $Q^2_{\max}$, so the numerical integral ends there. As a check of the numerical transform, the mass sum rule, the von Laue condition and $\int d^3r\,\sigma_N=\sigma_{\pi N}$ (Sec.~\ref{sec:densities}) hold to $2\times10^{-4}$. Within reasonable continuations the result is stable: $n=4$ lowers $\varepsilon_N(0)$ by $14\%$ but $\alpha(2S)$ by only $0.2\%$, and a monotone interpolation in place of the spline moves it by $0.04\GeVm$. The center of the densities comes mostly from the extrapolation, and a draw near the edge of the $\mathcal D_N$ band at $Q^2_{\max}$ can produce a repulsive core at small $r$, although the curve is well behaved where it is measured. Such a core lies where the static densities lose their meaning, inside the Compton wavelength, $\hbar/m_Nc=0.21$~fm~\cite{Jaffe:2020ebz,Panteleeva:2022uii}, and where the data no longer resolve them, $\hbar c/Q_{\max}=0.14$~fm. Eq.~(\ref{eq:admissible}) is therefore imposed only at $r\ge r_{\min}$.

\emph{Error model.} The published bands give the uncertainty at each $t$ but not its correlation across $t$. Drawing each tabulated point independently gives jagged curves whose Fourier transforms are dominated by noise, and the calibration fails ($\alpha(2S)\simeq1\GeVm$). We therefore shift each form factor as a whole within its band, with one standard-normal number per form factor and the upper or lower half-width according to its sign: the curves stay smooth, and their overall size, to which $\alpha$ is most sensitive, varies as much as the bands allow. Letting the displacements at the two ends of the tabulated range vary independently gives $\alpha(2S)=10.5\,^{+5.3}_{-3.7}\GeVm$, a $4\%$ effect well within the quoted uncertainty.

\emph{Scalar form factor.} We are not aware of a tabulation of $G_S(t)$ at spacelike $t$ comparable to the GFFs, and reconstruct it from the once-subtracted dispersion relation~\cite{Hoferichter:2012wf}
\begin{equation}
  \sigma(t)=\sigma_{\pi N}+\frac{t}{\pi}\int\!dt'\,
  \frac{\mathrm{Im}\,\sigma(t')}{t'(t'-t)} ,
  \label{eq:sigdisp}
\end{equation}
with the spectral function $\mathrm{Im}\,\sigma(t')$ digitized from Fig.~5 of the same reference. The subtraction constant $\sigma(0)=\sigma_{\pi N}=59.1$~MeV~\cite{Hoferichter:2015hva} fixes the normalization. To correct the limited accuracy of the digitization, we use the value of the form factor computed in Ref.~\cite{Hoferichter:2012wf} at $t=2M_\pi^2$. The integral is cut at $\sqrt{t_{\max}}=1.30$~GeV, and varying the cut over $1.10$--$1.50$~GeV gives the band, which is therefore a modeling systematic rather than a published envelope. The scalar radius comes out at $\langle r^{2}\rangle_S=1.10$~fm$^2$, four times $\langle r^{2}\rangle_A$: $\Vsig$ is broad and shallow whereas $\Vgrav$ is compact, and removing it shifts $\alpha(2S)$ by $1.7\%$.



\begin{thebibliography}{99}

\bibitem{Voloshin:1979uv}
M.~B.~Voloshin,
Sov. J. Nucl. Phys. \textbf{36} (1982), 143
ITEP-54-1979.

\bibitem{Peskin:1979va}
M.~E.~Peskin,
Nucl. Phys. B \textbf{156} (1979), 365-390
doi:10.1016/0550-3213(79)90199-8


\bibitem{Bhanot:1979vb}
G.~Bhanot and M.~E.~Peskin,
Nucl. Phys. B \textbf{156} (1979), 391-416
doi:10.1016/0550-3213(79)90200-1



\bibitem{Voloshin:2007dx}
M.~B.~Voloshin,
Prog. Part. Nucl. Phys. \textbf{61} (2008), 455-511
doi:10.1016/j.ppnp.2008.02.001
[arXiv:0711.4556 [hep-ph]].

\bibitem{Dubynskiy:2008mq}
S.~Dubynskiy and M.~B.~Voloshin,
Phys. Lett. B \textbf{666} (2008), 344-346
doi:10.1016/j.physletb.2008.07.086
[arXiv:0803.2224 [hep-ph]].


\bibitem{Eides:2015dtr}
M.~I.~Eides, V.~Y.~Petrov and M.~V.~Polyakov,
Phys. Rev. D \textbf{93} (2016) no.5, 054039
doi:10.1103/PhysRevD.93.054039
[arXiv:1512.00426 [hep-ph]].

\bibitem{Perevalova:2016dln}
I.~A.~Perevalova, M.~V.~Polyakov and P.~Schweitzer,
Phys. Rev. D \textbf{94} (2016) no.5, 054024
doi:10.1103/PhysRevD.94.054024
[arXiv:1607.07008 [hep-ph]].

\bibitem{Liu:2019tjn}
M.~Z.~Liu, Y.~W.~Pan, F.~Z.~Peng, M.~S{\'a}nchez S{\'a}nchez, L.~S.~Geng, A.~Hosaka and M.~Pavon Valderrama,
Phys. Rev. Lett. \textbf{122} (2019) no.24, 242001
doi:10.1103/PhysRevLett.122.242001
[arXiv:1903.11560 [hep-ph]].


\bibitem{Du:2019pij}
M.~L.~Du, V.~Baru, F.~K.~Guo, C.~Hanhart, U.-G.~Mei{\ss}ner, J.~A.~Oller and Q.~Wang,
Phys. Rev. Lett. \textbf{124} (2020) no.7, 072001
doi:10.1103/PhysRevLett.124.072001
[arXiv:1910.11846 [hep-ph]].


\bibitem{Eides:2017xnt}
M.~I.~Eides, V.~Y.~Petrov and M.~V.~Polyakov,
Eur. Phys. J. C \textbf{78} (2018) no.1, 36
doi:10.1140/epjc/s10052-018-5530-9
[arXiv:1709.09523 [hep-ph]].


\bibitem{Eides:2019tgv}
M.~I.~Eides, V.~Y.~Petrov and M.~V.~Polyakov,
Mod. Phys. Lett. A \textbf{35} (2020) no.18, 2050151
doi:10.1142/S0217732320501515
[arXiv:1904.11616 [hep-ph]].


\bibitem{Sugiura:2017vks}
T.~Sugiura, Y.~Ikeda and N.~Ishii,
EPJ Web Conf. \textbf{175} (2018), 05011
doi:10.1051/epjconf/201817505011
[arXiv:1711.11219 [hep-lat]].



\bibitem{Polyakov:2018aey}
M.~V.~Polyakov and P.~Schweitzer,
Phys. Rev. D \textbf{98} (2018) no.3, 034030
doi:10.1103/PhysRevD.98.034030
[arXiv:1801.08984 [hep-ph]].

\bibitem{Panteleeva:2018ijz}
J.~Y.~Panteleeva, I.~A.~Perevalova, M.~V.~Polyakov and P.~Schweitzer,
Phys. Rev. C \textbf{99} (2019) no.4, 045206
doi:10.1103/PhysRevC.99.045206
[arXiv:1802.09029 [hep-ph]].

\bibitem{LHCb:2016nsl}
R.~Aaij \textit{et al.} [LHCb],
Phys. Rev. D \textbf{95} (2017) no.1, 012002
doi:10.1103/PhysRevD.95.012002
[arXiv:1606.07898 [hep-ex]].

\bibitem{Cao:2024zlf}
X.~H.~Cao, F.~K.~Guo, Q.~Z.~Li and D.~L.~Yao,
Nature Commun. \textbf{16} (2025), 6979
doi:10.1038/s41467-025-62278-9
[arXiv:2411.13398 [hep-ph]].

\bibitem{Cao:2025dkv}
X.~H.~Cao, F.~K.~Guo, Q.~Z.~Li, B.~W.~Wu and D.~L.~Yao,
Eur. Phys. J. ST \textbf{235} (2026) no.9, 2121-2154
doi:10.1140/epjs/s11734-025-02025-9
[arXiv:2507.05375 [hep-ph]].

\bibitem{Panteleeva:2022uii}
J.~Y.~Panteleeva, E.~Epelbaum, J.~Gegelia and U.-G.~Mei{\ss}ner,
Eur. Phys. J. C \textbf{83} (2023) no.7, 617
doi:10.1140/epjc/s10052-023-11746-x
[arXiv:2211.09596 [hep-ph]].

\bibitem{Panteleeva:2023evj}
J.~Y.~Panteleeva, E.~Epelbaum, J.~Gegelia and U.-G.~Mei{\ss}ner,
JHEP \textbf{07} (2023), 237
doi:10.1007/JHEP07(2023)237
[arXiv:2305.01491 [hep-ph]].

\bibitem{Polyakov:2019lbq}
M.~V.~Polyakov and B.~D.~Sun,
Phys. Rev. D \textbf{100} (2019) no.3, 036003
doi:10.1103/PhysRevD.100.036003
[arXiv:1903.02738 [hep-ph]].

\bibitem{Pefkou:2021fni}
D.~A.~Pefkou, D.~C.~Hackett and P.~E.~Shanahan,
Phys. Rev. D \textbf{105} (2022) no.5, 054509
doi:10.1103/PhysRevD.105.054509
[arXiv:2107.10368 [hep-lat]].

\bibitem{Sun:2020wfo}
B.~D.~Sun and Y.~B.~Dong,
Phys. Rev. D \textbf{101} (2020) no.9, 096008
doi:10.1103/PhysRevD.101.096008
[arXiv:2002.02648 [hep-ph]].

\bibitem{Freese:2019bhb}
A.~Freese and I.~C.~Clo{\"e}t,
Phys. Rev. C \textbf{100} (2019) no.1, 015201
[erratum: Phys. Rev. C \textbf{105} (2022) no.5, 059901]
doi:10.1103/PhysRevC.100.015201
[arXiv:1903.09222 [nucl-th]].

\bibitem{Kim:2022wkc}
J.~Y.~Kim, B.~D.~Sun, D.~Fu and H.~C.~Kim,
Phys. Rev. D \textbf{107} (2023) no.5, 054007
doi:10.1103/PhysRevD.107.054007
[arXiv:2208.01240 [hep-ph]].

\bibitem{LHCb:2021uow}
R.~Aaij \textit{et al.} [LHCb],
Phys. Rev. Lett. \textbf{127} (2021) no.8, 082001
doi:10.1103/PhysRevLett.127.082001
[arXiv:2103.01803 [hep-ex]].

\bibitem{Novikov:1980fa}
V.~A.~Novikov and M.~A.~Shifman,
Z. Phys. C \textbf{8} (1981), 43
doi:10.1007/BF01429829

\bibitem{Polyakov:2002yz}
M.~V.~Polyakov,
Phys. Lett. B \textbf{555} (2003), 57-62
doi:10.1016/S0370-2693(03)00036-4
[arXiv:hep-ph/0210165 [hep-ph]].

\bibitem{Polyakov:2018zvc}
M.~V.~Polyakov and P.~Schweitzer,
Int. J. Mod. Phys. A \textbf{33} (2018) no.26, 1830025
doi:10.1142/S0217751X18300259
[arXiv:1805.06596 [hep-ph]].

\bibitem{Polyakov:2018rew}
M.~V.~Polyakov and P.~Schweitzer,
PoS \textbf{SPIN2018} (2019), 066
doi:10.22323/1.346.0066
[arXiv:1812.06143 [hep-ph]].

\bibitem{Jaffe:2020ebz}
R.~L.~Jaffe,
Phys. Rev. D \textbf{103} (2021) no.1, 016017
doi:10.1103/PhysRevD.103.016017
[arXiv:2010.15887 [hep-ph]].

\bibitem{Eides:2018lqg}
M.~I.~Eides and V.~Y.~Petrov,
Phys. Rev. D \textbf{98} (2018) no.11, 114037
doi:10.1103/PhysRevD.98.114037
[arXiv:1811.01691 [hep-ph]].

\bibitem{Hoferichter:2012wf}
M.~Hoferichter, C.~Ditsche, B.~Kubis and U.-G.~Mei{\ss}ner,
JHEP \textbf{06} (2012), 063
doi:10.1007/JHEP06(2012)063
[arXiv:1204.6251 [hep-ph]].


\bibitem{Hoferichter:2015hva}
M.~Hoferichter, J.~Ruiz de Elvira, B.~Kubis and U.-G.~Mei{\ss}ner,
Phys. Rept. \textbf{625} (2016), 1-88
doi:10.1016/j.physrep.2016.02.002
[arXiv:1510.06039 [hep-ph]].

\bibitem{Barnes:2005pb}
T.~Barnes, S.~Godfrey and E.~S.~Swanson,
Phys. Rev. D \textbf{72} (2005), 054026
doi:10.1103/PhysRevD.72.054026
[arXiv:hep-ph/0505002 [hep-ph]].

\bibitem{Gluck:1998xa}
M.~Gl{\"u}ck, E.~Reya and A.~Vogt,
Eur. Phys. J. C \textbf{5} (1998), 461-470
doi:10.1007/s100520050289
[arXiv:hep-ph/9806404 [hep-ph]].

\bibitem{LHCb:2019kea}
R.~Aaij \textit{et al.} [LHCb],
Phys. Rev. Lett. \textbf{122} (2019) no.22, 222001
doi:10.1103/PhysRevLett.122.222001
[arXiv:1904.03947 [hep-ex]].

\bibitem{Chen:2019asm}
R.~Chen, Z.~F.~Sun, X.~Liu and S.~L.~Zhu,
Phys. Rev. D \textbf{100} (2019) no.1, 011502
doi:10.1103/PhysRevD.100.011502
[arXiv:1903.11013 [hep-ph]].

\bibitem{LHCb:2021chn}
R.~Aaij \textit{et al.} [LHCb],
Phys. Rev. Lett. \textbf{128} (2022) no.6, 062001
doi:10.1103/PhysRevLett.128.062001
[arXiv:2108.04720 [hep-ex]].

\bibitem{Cheng:2004ru}
H.~Y.~Cheng, C.~K.~Chua and A.~Soni,
Phys. Rev. D \textbf{71} (2005), 014030
doi:10.1103/PhysRevD.71.014030
[arXiv:hep-ph/0409317 [hep-ph]].

\bibitem{Wu:2024xwy}
B.~Wu, X.~K.~Dong, M.~L.~Du, F.~K.~Guo and B.~S.~Zou,
Fund. Res. \textbf{5} (2025), 2530-2536
doi:10.1016/j.fmre.2025.07.005
[arXiv:2410.19526 [hep-ph]].

\bibitem{Chen:2019hmz}
Y.~H.~Chen,
Adv. High Energy Phys. \textbf{2019} (2019), 7650678
doi:10.1155/2019/7650678
[arXiv:1901.04126 [hep-ph]].

\bibitem{GlueX:2019mkq}
A.~Ali \textit{et al.} [GlueX],
Phys. Rev. Lett. \textbf{123} (2019) no.7, 072001
doi:10.1103/PhysRevLett.123.072001
[arXiv:1905.10811 [nucl-ex]].

\bibitem{Lyu:2024ttm}
Y.~Lyu, T.~Doi, T.~Hatsuda and T.~Sugiura,
Phys. Lett. B \textbf{860} (2025), 139178
doi:10.1016/j.physletb.2024.139178
[arXiv:2410.22755 [hep-lat]].

\bibitem{ParticleDataGroup:2026mpi}
F.~Takahashi \textit{et al.} [Particle Data Group],
Int. J. Mod. Phys. A \textbf{41} (2026) no.22, 2630011
doi:10.1142/s0217751x26300115

\bibitem{LHCb:2020kkc}
R.~Aaij \textit{et al.} [LHCb],
Phys. Rev. D \textbf{102} (2020) no.11, 112012
doi:10.1103/PhysRevD.102.112012
[arXiv:2007.11292 [hep-ex]].

\bibitem{Ji:1995sv}
X.~D.~Ji,
Phys. Rev. D \textbf{52} (1995), 271-281
doi:10.1103/PhysRevD.52.271
[arXiv:hep-ph/9502213 [hep-ph]].

\bibitem{Sun:2015enu}
W.~Sun \textit{et al.} [{\ensuremath{\chi}}QCD],
Chin. Phys. C \textbf{42} (2018) no.6, 063102
doi:10.1088/1674-1137/42/6/063102
[arXiv:1507.02541 [hep-ph]].

\bibitem{Dowdall:2013rya}
R.~J.~Dowdall, C.~T.~H.~Davies, G.~P.~Lepage and C.~McNeile,
Phys. Rev. D \textbf{88} (2013), 074504
doi:10.1103/PhysRevD.88.074504
[arXiv:1303.1670 [hep-lat]].

\bibitem{Yang:2014xsa}
Y.~B.~Yang, Y.~Chen, T.~Draper, M.~Gong, K.~F.~Liu, Z.~Liu and J.~P.~Ma,
Phys. Rev. D \textbf{91} (2015) no.7, 074516
doi:10.1103/PhysRevD.91.074516
[arXiv:1405.4440 [hep-ph]].

\bibitem{Abidin:2008ku}
Z.~Abidin and C.~E.~Carlson,
Phys. Rev. D \textbf{77} (2008), 095007
doi:10.1103/PhysRevD.77.095007
[arXiv:0801.3839 [hep-ph]].

\bibitem{Colangelo:2001df}
G.~Colangelo, J.~Gasser and H.~Leutwyler,
Nucl. Phys. B \textbf{603} (2001), 125-179
doi:10.1016/S0550-3213(01)00147-X
[arXiv:hep-ph/0103088 [hep-ph]].

\bibitem{Yndurain:2005gb}
F.~J.~Yndurain,
[arXiv:hep-ph/0510317 [hep-ph]].

\bibitem{Ferretti:2018ojb}
J.~Ferretti, E.~Santopinto, M.~Naeem Anwar and M.~A.~Bedolla,
Phys. Lett. B \textbf{789} (2019), 562-567
doi:10.1016/j.physletb.2018.09.047
[arXiv:1807.01207 [hep-ph]].

\bibitem{Deng:2016stx}
W.~J.~Deng, H.~Liu, L.~C.~Gui and X.~H.~Zhong,
Phys. Rev. D \textbf{95} (2017) no.3, 034026
doi:10.1103/PhysRevD.95.034026
[arXiv:1608.00287 [hep-ph]].

\bibitem{Deng:2016ktl}
W.~J.~Deng, H.~Liu, L.~C.~Gui and X.~H.~Zhong,
Phys. Rev. D \textbf{95} (2017) no.7, 074002
doi:10.1103/PhysRevD.95.074002
[arXiv:1607.04696 [hep-ph]].

\bibitem{Eichten:2007qx}
E.~Eichten, S.~Godfrey, H.~Mahlke and J.~L.~Rosner,
Rev. Mod. Phys. \textbf{80} (2008), 1161-1193
doi:10.1103/RevModPhys.80.1161
[arXiv:hep-ph/0701208 [hep-ph]].

\bibitem{Chen:2019gty}
Y.~H.~Chen and F.~K.~Guo,
Phys. Rev. D \textbf{100} (2019) no.5, 054035
doi:10.1103/PhysRevD.100.054035
[arXiv:1906.05766 [hep-ph]].

\bibitem{Panteleeva:2020ejw}
J.~Y.~Panteleeva and M.~V.~Polyakov,
Phys. Lett. B \textbf{809} (2020), 135707
doi:10.1016/j.physletb.2020.135707
[arXiv:2004.02912 [hep-ph]].

\bibitem{Sobol:1967}
I.~M.~Sobol',
USSR Comput. Math. and Math. Phys. \textbf{7} (1967) no.4, 86-112
doi:10.1016/0041-5553(67)90144-9.

\end{thebibliography}
\end{document}